\documentclass[review,12pt]{elsarticle}

\usepackage{amsmath,amssymb,amsfonts,amsthm}
\usepackage{algorithm}
\usepackage{algorithmic}
\usepackage{graphicx}
\usepackage{textcomp}
\usepackage{xcolor}
\usepackage{booktabs}
\usepackage{multirow}
\usepackage{url}
\usepackage{microtype}
\usepackage{rotating}
\usepackage{adjustbox}
\usepackage{geometry}
\usepackage{subcaption}
\usepackage{array}
\usepackage{enumitem}
\usepackage{mathtools}
\usepackage{tikz}
\usetikzlibrary{arrows.meta,positioning,calc}
\usepackage[hidelinks]{hyperref}

\makeatletter
\def\ps@pprintTitle{%
  \let\@oddhead\@empty
  \let\@evenhead\@empty
  \def\@oddfoot{}%
  \let\@evenfoot\@oddfoot}
\makeatother

\newtheorem{definition}{Definition}

\newtheorem{proposition}{Proposition}
\newdefinition{remark}{Remark}

\newcommand{\A}{\mathcal{A}}
\newcommand{\src}{\triangleright}
\newcommand{\snk}{\blacksquare}
\newcommand{\OPT}{\operatorname{OPT}}
\newcommand{\inset}[1]{{}^{\bullet}#1}
\newcommand{\outset}[1]{#1^{\bullet}}
\newcommand{\Fss}{\mathcal{S}}%
\newcommand{\Sk}{\mathcal{S}_k}%
\newcommand{\Wfull}{W_{\mathrm{full}}}
\newcommand{\gap}{\operatorname{gap}}

\newcommand{\BisectSolvesFourBpicFifteen}{17}
\newcommand{\BisectSolvesMax}{17}

\newcommand{\CovGainMedian}{29}
\newcommand{\CovKminMax}{75\%}
\newcommand{\CovKminMin}{19\%}

\newcommand{\CovKneeFourMedian}{78\%}

\newcommand{\DecompFourGreedyBudgetShiftMean}{$-1$}
\newcommand{\DecompFourKminToKneeMedian}{$+50$}

\newcommand{\DecompGreedyN}{39}

\newcommand{\DecompGreedyTotalPositive}{27}
\newcommand{\DecompKminToKneeMedian}{$+27$}

\newcommand{\DecompKminToKneeWins}{12}

\newcommand{\DecompPlainN}{26}

\newcommand{\DecompPlainTotalPositive}{4}

\newcommand{\DeltaERelBestMax}{54\%}
\newcommand{\DeltaERelBestMedian}{27\%}
\newcommand{\DeltaERelBestMin}{6\%}

\newcommand{\EqbFitGMedianDiff}{$+28$}

\newcommand{\EqbFitTWEMedianDiff}{$+9$}

\newcommand{\EqbWGapGMedian}{30\%}
\newcommand{\EqbWGapTWEMedian}{10\%}

\newcommand{\ExcessSMfMedian}{46\%}
\newcommand{\ExcessTWEMedian}{43\%}

\newcommand{\FitNonMonotoneN}{4}

\newcommand{\FitOKneeFourvsGMedianDiff}{$+26$}

\newcommand{\FitOKneeFourvsGWins}{11}
\newcommand{\FitOKneeFourvsSMfMedianDiff}{$+1$}

\newcommand{\FitOKneeFourvsTWEMedianDiff}{$+3$}

\newcommand{\FitOKneeThreevsGMedianDiff}{$+8$}

\newcommand{\FitOKneeThreevsGWins}{9}

\newcommand{\FitOKneeThreevsTWEMedianDiff}{$-6$}

\newcommand{\FitOMMax}{0.76}
\newcommand{\FitOMMin}{0.11}

\newcommand{\FrontMedianDk}{6}
\newcommand{\FrontMedianDkFour}{10}

\newcommand{\FrontNLogs}{13}
\newcommand{\FrontSmallMaxVertices}{53}
\newcommand{\FrontSmallN}{11}

\newcommand{\FrontSolveSmallMax}{4.9}

\newcommand{\FrontSolveSmallMedianAll}{0.04}

\newcommand{\FrontWindowBudgetsBpicFifteen}{193}
\newcommand{\FrontWindowBudgetsFourBpicEleven}{427}

\newcommand{\FrontWindowHoursBpicFifteen}{1.5}
\newcommand{\FrontWindowTotalBpicEleven}{85}

\newcommand{\FrontWindowTotalSmallMax}{50}

\newcommand{\KminPathN}{5}

\newcommand{\LoopLogsN}{12}
\newcommand{\LoopTraceShareMax}{100\%}
\newcommand{\LoopTraceShareMin}{3\%}
\newcommand{\LpCutsTightN}{11}

\newcommand{\NestLogsN}{12}

\newcommand{\NestNotNested}{109}
\newcommand{\NestPairs}{279}
\newcommand{\NestShare}{39\%}

\newcommand{\OptMultiLogsN}{6}
\newcommand{\OptSpreadFitMax}{6}

\newcommand{\PrecOMEmptyN}{4}

\newcommand{\TimeLexMax}{69}

\newcommand{\TimeLexUnderOne}{10}
\newcommand{\TimeTwoStageRatioMax}{25.1}
\newcommand{\TimeTwoStageRatioMin}{1.3}

\newcommand{\SubOKneeFourvsTWEGPHolmAll}{0.055}

\begin{document}

\begin{frontmatter}

\title{Exact sound edge filtering of directly-follows graphs for process mining: heuristic gaps and the budget--frequency frontier}

\author{Krzysztof Kluza}
\ead{kluza@agh.edu.pl}
\address{AGH University of Krakow, al. Mickiewicza 30, 30-059 Krak\'ow, Poland}

\begin{abstract}
Directly-follows graphs (DFGs) are a common first view of an event log in process-mining tools, but on real-life logs they are too dense and need filtering. Sound filtering, unlike a~frequency threshold, keeps every activity on a path from start to end. Finding the sound DFG with the fewest edges is NP-hard, yet neither existing heuristics nor this objective has been evaluated with exact optima. This paper solves this problem exactly with a mixed-integer linear program and introduces a fixed-budget variant defining the budget--frequency frontier. On~13 benchmark logs, every instance is solved to proven optimality, the fewest-edges variant within about a second on all but one log and in \TimeLexMax\,s on the hardest. The smallest heuristic DFG has \DeltaERelBestMin--\DeltaERelBestMax{} more edges than the minimum, while at equal size heuristics retain a~median of \EqbWGapTWEMedian{} or \EqbWGapGMedian{} less frequency than optimal, depending on the heuristic. Such optima fit the log significantly better but are not systematically more precise. The fewest-edges objective is too strict, as its optimum is a single sequence on \KminPathN{} logs. Frontier knees provide practical default budgets above this minimum. Optimal edge sets are often not nested, so~no frequency-threshold filter is optimal at every budget.
\end{abstract}

\begin{keyword}
Process mining \sep Directly-follows graph \sep Sound edge filtering \sep Mixed-integer linear programming \sep Pareto frontier \sep Knee detection
\end{keyword}

\end{frontmatter}

\section{Introduction}
\label{sec:introduction}

Process mining extracts knowledge about business processes from event logs, and in many process-mining tools a directly-follows graph (DFG) is the first view of a log. On real-life logs, this graph has too many edges to read, so it must be filtered. Keeping every activity on a path from the start to the end of the process with the fewest edges is NP-hard, and for the variant that also maximises the retained frequency only heuristics have been proposed~\cite{chapelacampa2022efficient}. The goal of this paper is to measure, by exact optimisation, how far these heuristics are from the optimum, and to assess whether the fewest-edges optimum is the DFG that a user should see.

A DFG is easy to compute from an event log and seems easy to read~\cite{vanderaalst2019practitioner}.
On real-life logs, however, infrequent behaviour adds many edges and turns the full DFG into a ``spaghetti'' model. The usual filter is a frequency threshold, typically set with a slider, which keeps only the edges above a chosen frequency. Such a threshold controls the size of the graph only indirectly, since the analyst chooses a frequency rather than a number of edges. Applied as a plain cut-off, it could also leave activities that no longer lie on any path from the start to the end of the process. Many tools therefore filter so that the activities stay connected, or even so that each of them lies on a path from the start to the end of the process. Apromore guarantees the latter with a greedy approach~\cite{chapelacampa2022efficient}.

Chapela-Campa et al.~\cite{chapelacampa2022efficient} made this requirement explicit. Following Leemans et al.~\cite{leemans2019directly}, they call a filtered DFG \emph{sound} if every activity lies on a path from the source to the sink, the artificial vertices that mark the start and the end of the process. \emph{Sound edge filtering} is the task of choosing the edges of a sound filtered DFG. In the variant defined in~\cite{chapelacampa2022efficient}, the filtered DFG must have the fewest edges and, among those, the largest total frequency. Such a DFG is called a Maximum Weight Maximally Filtered DFG (MWMF-DFG) there and a \emph{minimum sound DFG} here. In~\cite{chapelacampa2022efficient}, five heuristics were proposed for it and compared with each other on 13 real-life logs, but, to the best of the author's knowledge, no exact optimum has been computed. Without optima, two errors cannot be told apart: a heuristic may miss the optimum, and the optimum itself may keep too little of the log to be useful to an analyst. This paper computes these optima, adds a fixed-budget variant with its exact frontier, and measures both errors, that of the heuristics and that of the fewest-edges objective.

The second variant has a fixed \emph{edge budget} $k$. It asks for a sound DFG with exactly $k$ edges and the largest total frequency. Solved for every $k$, it gives the \emph{budget--frequency frontier} $W^{*}(k)$, the largest frequency that a sound DFG with $k$ edges can retain. Both variants are solved exactly with a mixed-integer linear program (MILP), in which two network flows ensure that every activity is reachable from the source and can reach the sink.
The optima make two \emph{heuristic gaps} measurable: the excess size, which counts the edges that a heuristic DFG keeps beyond the minimum, and the selection loss, which is the frequency that it gives up compared with the optimum of its own size. Knees of the frontier, beyond which further edges add much less frequency, give reproducible default budgets. This paper addresses five research questions:
\begin{description}
    \item[RQ1.] Can both variants of sound edge filtering be solved to proven optimality on real-life event logs in practical time, and how fast?
    \item[RQ2.] How far are the heuristics of~\cite{chapelacampa2022efficient} from the minimum sound DFG in size, and from the optimal frequency at their own size?
    \item[RQ3.] At equal size, do optimal DFGs reflect the behaviour of the log better than heuristic DFGs in terms of fitness and precision?
    \item[RQ4.] How does the optimal retained frequency grow with the edge budget, and are optimal edge sets of consecutive budgets nested?
    \item[RQ5.] Where do the knees of the frontier lie, and how do the optimal DFGs at the knees compare with the heuristics in size, fitness and precision?
\end{description}

The contributions answer them in turn:
\begin{enumerate}
    \item \emph{Exact models and a new variant of the problem.} The fixed-budget variant and its exact frontier are introduced here, and the two-flow model is proven exact. The formulation is deliberately standard, chosen for transparency and reproducibility, and it solves every instance of~\cite{chapelacampa2022efficient} to proven optimality (RQ1).
    \item \emph{The first measurement of the heuristic gaps.} No heuristic reaches the minimum size on any real-life log, and on all logs but one every heuristic retains less frequency than the optimum of its own size (RQ2).
    \item \emph{More frequency gives a better fit but does not guarantee better behaviour.} At equal size, optimal DFGs have a significantly higher fitness than heuristic DFGs, but their precision shows no systematic gain (RQ3).
    \item \emph{The exact frontier and the error of the objective.} The minimum sound DFG often keeps too little of the log, so the fewest-edges objective itself is a source of error. Optimal edge sets of consecutive budgets are often not nested, so no threshold slider can be optimal at every budget (RQ4).
    \item \emph{Default budgets at the knees.} The knees of the frontier in a sparse and a wide window of budgets give default budgets. Bisection finds them with few solves, using a criterion proven for concave frontiers. At the wide knee, the optimal DFG is similar in size to the Greedy-pruned DFGs yet fits the log significantly better (RQ5).
\end{enumerate}

The exact models apply not only to DFGs of event logs but to any directed graph with positive edge weights in which every vertex lies on a path from an entry to an exit vertex, where they solve a weighted, budgeted variant of the minimum spanning strong subgraph problem~\cite{khuller1995approximating}. For researchers, these exact optima give a benchmark against which new heuristics for sound edge filtering can be measured. For tool developers, they show what an exact filter costs and gains over the heuristics.

The remainder of the paper is organised as follows. Section~\ref{sec:related} positions this research within related work, and Section~\ref{sec:problem_formulation} introduces the problem and the heuristics on a small illustrative example. Section~\ref{sec:exact} presents the exact models, the frontier and its knees. Section~\ref{sec:setup} describes the experimental setup, and Section~\ref{sec:experiments} answers the research questions. The implications and limitations are discussed in Section~\ref{sec:limitations}, and Section~\ref{sec:conclusion} concludes the paper.
\section{Related Work}
\label{sec:related}

The following areas of research are related to this work: DFG filtering, sound edge filtering and its heuristics, exact optimisation in process discovery and graph sparsification, and knees of bi-objective frontiers.

\subsection{DFG filtering}
\label{sec:related_dfg}
The DFG cannot represent concurrency and may suggest paths that no case follows~\cite{vanderaalst2019practitioner}. On real-life logs it is also too dense, so it is usually simplified before it is shown. The Fuzzy Miner~\cite{guenther2007fuzzy} aggregates and abstracts nodes and edges by significance and correlation. Leemans et al.~\cite{leemans2019directly} filter infrequent directly-follows relations together with the traces that contain them, and Conforti et al.~\cite{conforti2017filtering} remove infrequent behaviour from the log before discovery. Several discovery algorithms include a filtering step as well. 
The Flexible Heuristics Miner~\cite{weijters2011flexible} keeps edges whose dependency measure exceeds a threshold.
The Inductive Miner -- infrequent~\cite{leemans2013discovering} removes infrequent edges from the DFG and from the eventually-follows graph that it uses to find sequence cuts, and Split Miner~\cite{augusto2019splitminer} prunes the DFG with a widest-path criterion. Fahland and van der Aalst~\cite{fahland2013simplifying} simplify discovered Petri nets while controlling the balance between overfitting and underfitting. Stochastic process mining treats frequencies as part of the model, that is, a model describes not only which behaviour is possible but also how likely it is. Earth Movers' Stochastic Conformance~\cite{leemans2021emsc} compares the stochastic languages of a log and a model, and Alkhammash et al.~\cite{alkhammash2024stochastic} discover sound stochastic DFGs by grammatical inference. These approaches use frequencies to describe or compare behaviour, whereas sound edge filtering uses them to decide which edges to keep.

\subsection{Sound edge filtering and its heuristics}
\label{sec:related_sound}
Chapela-Campa et al.~\cite{chapelacampa2022efficient} relate MWMF-DFG to the minimum spanning strong subgraph problem~\cite{khuller1995approximating} and argue that it is NP-hard, which Section~\ref{sec:fixedk} confirms by a reduction from that problem. Their five heuristics (Section~\ref{sec:heuristics}) build on maximum branchings~\cite{chuliu1965shortest,edmonds1967optimum}, the filter of Split Miner~\cite{augusto2019splitminer} and a greedy deletion of edges. A DFG is sound exactly when it becomes strongly connected after adding the edge from the sink to the source. MWMF-DFG therefore asks for a minimum spanning strong subgraph that contains this forced edge.
The minimum spanning strong subgraph problem has been studied mainly through approximation algorithms~\cite{vetta2001mscs,zhao2003mscs}. On strongly connected graphs, it is equivalent to the minimum equivalent graph problem, which asks for the smallest subgraph with the same reachability. This problem has long had exact algorithms~\cite{moyles1969meg,martello1982meg}. Both the approximation and the exact algorithms minimise the number of edges only. As far as the author knows, they handle neither the secondary frequency objective of~\cite{chapelacampa2022efficient} nor a prescribed edge budget, which the frontier requires, so they are not evaluated here.

\subsection{Exact optimisation in process discovery and graph sparsification}
\label{sec:related_opt}
The ILP Miner~\cite{vanderwerf2008ilp,vanzelst2018ilp} finds places of a Petri net by solving ILPs over the language of the log, with constraints that make the resulting workflow net relaxed sound. Heuristic optimisation is also used in discovery. ProDiGen~\cite{vazquez2015prodigen} searches for process models with a genetic algorithm, and De Oliveira et al.~\cite{deoliveira2020optimal} maximise the replayability of a model under upper bounds on its numbers of nodes and edges with heuristics such as tabu search. Neither gives a proven optimum. The closest exact model on directly-follows relations is that of Conforti et al.~\cite{conforti2017filtering}. 
Their ILP keeps every frequent arc of the log automaton, a DFG without artificial start and end vertices, and adds the fewest infrequent arcs such that every required state lies on a path from an initial to a final state.
The ILP neither maximises the retained frequency nor fixes the number of arcs, and its result is used to filter the log.
Tavakoli-Zaniani et al.~\cite{tavakoli2022} select the activities and arcs of the dependency graph of a heuristic miner with an ILP that requires every selected activity to lie on a path from the initial to the final activity. Their model differs from the present one in three ways. First, a dependency graph represents causal relations and leaves concurrent activities unconnected, whereas a DFG represents observed direct successions. Second, the ILP maximises the sum of the dependency measures of the selected arcs, under user-defined thresholds and upper bounds on the numbers of activities and arcs. It therefore neither minimises nor fixes the number of arcs, and it gives no frontier over edge budgets. Third, it enforces the paths with loop-free arc subsets and ordering variables, not with flows. Accordingly, it is evaluated against heuristic miners by the quality of the resulting graphs, not as a reference optimum for filtering heuristics. 
Flow-based formulations of reachability are standard in network design~\cite{magnanti1995optimal}.
The single-commodity formulation is chosen here because it is compact. With the degree cuts (Section~\ref{sec:twoflow}), its LP bound rounds up to the minimum size on \LpCutsTightN{} of the 13 logs (Section~\ref{sec:rq1}), so stronger multi-commodity or cut-based formulations are not needed at this scale. What is new is the exact optimum of both variants, the fixed-budget variant with its frontier, and the measurement of both errors, that of the heuristics and that of the fewest-edges objective.

\subsection{Knees of bi-objective frontiers}
\label{sec:related_knee}
Optimising the retained frequency for every edge budget is an instance of the $\varepsilon$-constraint method~\cite{mavrotas2009epsilon}, in which one objective is optimised while the other is bounded. A weighted sum of the two objectives, which amounts to a price per edge, reaches every point of the frontier only if the frontier is concave. A fixed budget reaches every point in any case, and two of the 13 frontiers are not concave within the knee windows (Section~\ref{sec:knees}). A knee of a frontier, where a further gain in one objective costs disproportionately much in the other, is a common choice of a preferred solution~\cite{branke2004knees,deb2011knee}. Among the knee detectors for discrete curves, Kneedle~\cite{satopaa2011finding}, in its basic form, selects the point farthest above the chord of the normalised curve.
\section{Preliminaries and Problem Statement}
\label{sec:problem_formulation}

The definitions follow Chapela-Campa et al.~\cite{chapelacampa2022efficient}, with a simplified notation where possible.

\subsection{Event logs and directly-follows graphs}
\label{sec:logs_dfgs}

Let $\A$ be the set of activities. A trace $\sigma\in\A^{+}$ is the non-empty sequence of activities of one case, in which an activity may occur several times. 
An event log is a multiset of traces $L\colon\A^{+}\to\mathbb{N}$, where $L(\sigma)$ is the number of cases that follow $\sigma$. Its variants are the distinct traces with $L(\sigma)>0$, written $\sigma\in L$.
A log is written as a list of its variants with these numbers as exponents. For example, in $L=[\langle A,B\rangle^{3},\langle A,C\rangle]$, $L(\langle A,B\rangle)=3$ and $L(\langle A,C\rangle)=1$. Every variant $\sigma=\langle a_1,\dots,a_m\rangle$ of length $m\geq1$ is extended with an artificial source $\src$ and an artificial sink $\snk$ to $\widehat{\sigma}=\langle\src,a_1,\dots,a_m,\snk\rangle$. For $u,v\in\A\cup\{\src,\snk\}$, the number of positions at which $u$ is immediately followed by $v$ in $\widehat\sigma$ is denoted $N_{u,v}(\widehat\sigma)$. The weight, or frequency, of the directly-follows relation is
\[
\omega(u,v)=\sum_{\sigma\in L} L(\sigma)\,N_{u,v}(\widehat\sigma).
\]
\begin{definition}[Full DFG of a log]

Let $V=\A_L\cup\{\src,\snk\}$, where $\A_L\subseteq\A$ is the set of activities occurring in $L$.
The full DFG of $L$ is the graph $G=(V,E)$ with positive edge weights $\omega$ and
\[
E=\{(u,v)\in V\times V:u\neq v,\ \omega(u,v)>0\}.
\]
Its total weight is $\Wfull=\sum_{e\in E}\omega(e)$, including the edges from $\src$ and to $\snk$.
\end{definition}
Throughout, $|V|$ counts the source and the sink. The sets $\inset{v}$ and $\outset{v}$ contain the incoming and outgoing edges of $v$. 
In this paper, a filtered DFG $(V,E')$ keeps all vertices of $G$ and a subset $E'\subseteq E$ of its edges, so it is spanning by construction. Below, it is identified with its edge set $E'$.
The weight of an edge set $E'$ is $W(E')=\sum_{e\in E'}\omega(e)$, and its \emph{retained weight} is the share $W(E')/\Wfull$. Weights are frequencies of directly-follows relations, so the retained weight is also called the retained frequency. A self-loop $(v,v)$ never affects soundness, so self-loops are excluded from $E$, and hence from $|E|$ and $\Wfull$.

\subsection{Soundness}
\label{def:dfg_soundness}
\label{lem:strong}

A DFG is sound~\cite{leemans2019directly} if every vertex lies on a path from $\src$ to $\snk$, that is, it is reachable from $\src$ and can reach $\snk$. For a DFG $G=(V,E)$, the family of its sound edge sets is $\Fss(G)=\{E'\subseteq E:(V,E')\text{ is sound}\}$. This notion is weaker than the soundness of workflow nets. It concerns only the graph structure and says nothing about behaviour, such as proper completion. The full DFG of a log is sound, as every activity occurs in a trace from $\src$ to $\snk$.

\subsection{Sound edge filtering and the MWMF-DFG problem}
\label{sec:mwmf}

Sound edge filtering is the task of choosing a sound spanning edge set of a DFG. Its minimum-size variant, the problem of~\cite{chapelacampa2022efficient}, asks for an MWMF-DFG, defined as follows.
\begin{definition}[Maximum Weight Maximally Filtered DFG (MWMF-DFG)~\cite{chapelacampa2022efficient}]
Let
\[
k_{\min}=\min_{E'\in\Fss(G)}|E'|.
\]
An MWMF-DFG of $G$ is $(V,E^{*})$ with
\[
E^{*}\in\arg\max\Big\{W(E'): E'\in\Fss(G),\ |E'|=k_{\min}\Big\},
\]
equivalently a lexicographic minimiser over $\Fss(G)$ of $\big(|E'|,\,-W(E')\big)$.
\end{definition}
An MWMF-DFG is called a minimum sound DFG below. Size has strict priority over weight.
This strictness motivates the second variant, with a fixed edge budget (Section~\ref{sec:fixedk}).

\subsection{Heuristics of Chapela-Campa et al.}
\label{sec:heuristics}

The five heuristics are summarised below. Their full specifications are in~\cite{chapelacampa2022efficient}, and Section~\ref{sec:setup_logs} describes the implementations used here.

\paragraph{Greedy (G)}
Greedy prunes the full DFG by scanning its edges from the lightest to the heaviest, with ties in input order, and deleting every edge whose removal keeps the graph sound. The result is inclusion-minimal, that is, no edge can be removed without losing soundness. An edge needed when scanned stays needed, as later steps only remove edges.

\paragraph{Two Ways Edmonds (TWE)}
TWE builds the DFG from two trees and keeps the union of the heaviest out-tree, which reaches every vertex from the source, and the heaviest in-tree, which brings every vertex to the sink. Both are maximum-weight spanning arborescences, computed by the Chu--Liu--Edmonds algorithm~\cite{chuliu1965shortest,edmonds1967optimum}, the in-tree on the graph with all edges reversed. The result is sound and has at most $2(|V|-1)$ edges, fewer when both trees choose the same edge.

\paragraph{Split Miner filtering (SMf)}
Like TWE, SMf keeps the union of an out-tree and an in-tree, but it chooses their edges by path capacity, not by total weight. The capacity of a path is the weight of its lightest edge, and a widest path between two vertices is one of maximum capacity. For every $v\neq\src$, SMf keeps the edge into $v$ of a tree of widest paths from the source, and for every $v\neq\snk$ the edge out of $v$ of a tree of widest paths to the sink. The union is sound and has at most $2(|V|-1)$ edges.\footnote{Only the filtering component of Split Miner is used. Its short-cycle pruning step is omitted, as in~\cite{chapelacampa2022efficient}.}

\paragraph{TWE+G and SMf+G}
These heuristics apply Greedy to the DFG returned by TWE or SMf. G, TWE+G and SMf+G are called Greedy-pruned below.

\subsection{Illustrative example}
\label{sec:running}

\newsavebox{\examplefrontierbox}
\begin{figure*}[!tp]
\centering
\captionsetup[sub]{skip=9pt} %
\sbox{\examplefrontierbox}{\includegraphics[width=0.49\textwidth]{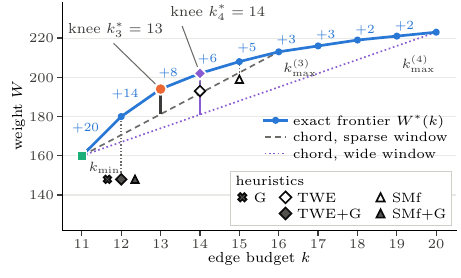}}
\begin{subfigure}[b]{0.49\textwidth}
\centering
\parbox[c][\ht\examplefrontierbox][c]{\linewidth}{\includegraphics[width=\linewidth]{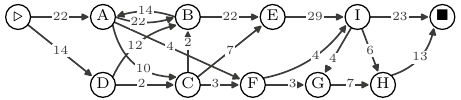}}
\caption{Full DFG: 20 edges, $\Wfull=223$.}
\label{fig:running_full}
\end{subfigure}\hfill
\begin{subfigure}[b]{0.49\textwidth}
\centering
\usebox{\examplefrontierbox}
\caption{Exact frontier $W^{*}(k)$, knees and heuristics.}
\label{fig:running_frontier}
\end{subfigure}

\vspace{8mm} %
\begin{subfigure}[t]{0.49\textwidth}
\centering
\includegraphics[width=\linewidth]{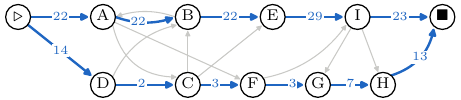}
\caption{$\OPT(k_{\min}){=}\OPT(11)$: $W=160$, $F=0.864$, $P_{\text{ent}}=0.826$.}
\label{fig:running_kmin}
\end{subfigure}\hfill
\begin{subfigure}[t]{0.49\textwidth}
\centering
\includegraphics[width=\linewidth]{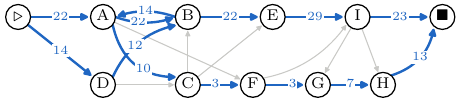}
\caption{$\OPT(k^{*}_{3}){=}\OPT(13)$: $W=194$, $F=0.925$, $P_{\text{ent}}=0.796$.}
\label{fig:running_knee}
\end{subfigure}

\vspace{8mm} %
\begin{subfigure}[t]{0.49\textwidth}
\centering
\includegraphics[width=\linewidth]{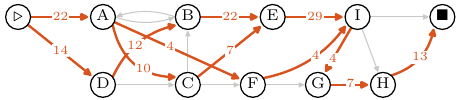}
\caption{G $=$ TWE+G $=$ SMf+G, 12 edges: $W=148$, $F=0.627$, $P_{\text{ent}}=0.701$.}
\label{fig:running_g}
\end{subfigure}\hfill
\begin{subfigure}[t]{0.49\textwidth}
\centering
\includegraphics[width=\linewidth]{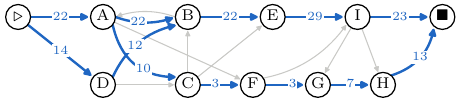}
\caption{$\OPT(12)$: $W=180$, $F=0.890$, $P_{\text{ent}}=0.788$.}
\label{fig:running_opt_g}
\end{subfigure}

\vspace{8mm} %
\begin{subfigure}[t]{0.49\textwidth}
\centering
\includegraphics[width=\linewidth]{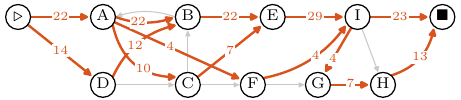}
\caption{TWE, 14 edges: $W=193$, $F=0.884$, $P_{\text{ent}}=0.657$.}
\label{fig:running_twe}
\end{subfigure}\hfill
\begin{subfigure}[t]{0.49\textwidth}
\centering
\includegraphics[width=\linewidth]{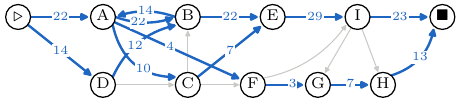}
\caption{$\OPT(k^{*}_{4}){=}\OPT(14)$: $W=202$, $F=0.963$, $P_{\text{ent}}=0.726$.}
\label{fig:running_opt_twe}
\end{subfigure}

\vspace{8mm} %
\begin{subfigure}[t]{0.49\textwidth}
\centering
\includegraphics[width=\linewidth]{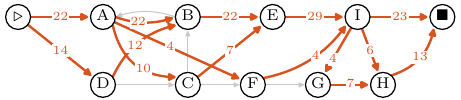}
\caption{SMf, 15 edges: $W=199$, $F=0.901$, $P_{\text{ent}}=0.631$.}
\label{fig:running_smf}
\end{subfigure}\hfill
\begin{subfigure}[t]{0.49\textwidth}
\centering
\includegraphics[width=\linewidth]{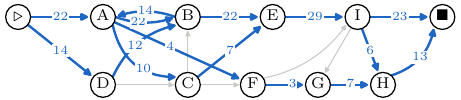}
\caption{$\OPT(15)$: $W=208$, $F=0.978$, $P_{\text{ent}}=0.715$.}
\label{fig:running_opt_smf}
\end{subfigure}

\caption{Illustrative example on a small artificial log. (a)~Full DFG. (b)~Exact frontier with the marginal gain at each budget, the two knees with their distances above the chords, and the heuristic DFGs at their own sizes. (c)--(d)~Optimal DFGs at $k_{\min}$ and at $k^{*}_{3}$. (e)--(j)~Heuristic DFGs (orange) and the optimal DFGs of the same size (blue). Grey: edges not kept. Definitions: $W^{*}$ and $\OPT$ (Section~\ref{sec:fixedk}), knees (Section~\ref{sec:pareto}), trace fitness $F$ and precision $P_{\text{ent}}$ (Section~\ref{sec:quality}).}
\label{fig:running}
\end{figure*}

Figure~\ref{fig:running} illustrates the problem and the heuristics on a small artificial log. The log was chosen so that, on a graph small enough to follow by hand, every heuristic shows both heuristic gaps, an excess size and a selection loss. The example recurs in the following sections. It shows how the heuristic DFGs can differ from the optimal ones and how the optimum changes with the budget. How often such differences occur on real-life logs is measured in Section~\ref{sec:experiments}. The log for the illustrative example has 36 traces of six variants:
\begin{align*}
L=[\,&\langle A,B,E,I\rangle^{22},\ \langle D,B,A,C,E,I,H\rangle^{6},\ \langle D,B,A,C,F,G,H\rangle^{3},\\
&\langle D,B,A,F,I,G,H\rangle^{2},\ \langle D,C,B,A,F,I,G,H\rangle^{2},\ \langle D,B,A,C,E,I\rangle\,].
\end{align*}
Its full DFG (Fig.~\ref{fig:running}a) has 11 vertices (9 activities, $\src$, $\snk$), 20 edges and $\Wfull=223$.
The minimum sound DFG (Fig.~\ref{fig:running}c) is unique, with $k_{\min}=11$ edges and weight 160. It consists of two paths: the most frequent variant $\langle A,B,E,I\rangle$, followed by 22 traces, and a path through $D$, $C$, $F$, $G$ and $H$ that no trace follows. It drops $(B,A)$, which all 14 traces that start with $D$ need. The fewest-edges objective can thus remove frequent behaviour.

No heuristic reaches $k_{\min}$, and each retains less weight than the optimum of its size (Fig.~\ref{fig:running}b). Here $W^{*}(k)$ denotes the largest weight of a sound DFG with $k$ edges, and $\OPT(k)$ such a DFG (Section~\ref{sec:fixedk}). The three Greedy-pruned heuristics return the same DFG, with 12 edges and weight 148 against the optimum $W^{*}(12)=180$ (Fig.~\ref{fig:running}e,f). It even has more edges and less weight than the minimum sound DFG $\OPT(k_{\min})$ (Fig.~\ref{fig:running}c). Greedy first deletes $(C,B)$ and $(D,C)$, of weight 2, and $(C,F)$ and $(F,G)$, of weight 3. Now $(A,F)$ and $(F,I)$ are the only edges into and out of $F$, and $(I,G)$ the only edge into $G$, so they must stay.
Greedy then deletes $(I,H)$ and $(B,A)$, of weights 6 and 14, and late in the scan $(A,B)$ and $(I,\snk)$, of weights 22 and 23 and both on the most frequent variant.
 No trace can then be replayed on this DFG without a deviation. TWE (14 edges, weight 193 against 202) and SMf (15 edges, 199 against 208) err differently (Fig.~\ref{fig:running}g--j). Their out-tree enters the activity $G$ by $(I,G)$ and their in-tree leaves $F$ by $(F,I)$, each the heavier of two candidates, whereas the optimum serves both with the single edge $(F,G)$ and spends the saved edge on $(B,A)$. In this example, the optimum at the size of each heuristic has both a higher fitness and a higher precision.
\section{Exact Models, Frontier and Knee}
\label{sec:exact}
\label{sec:milp}
\label{sec:exact_milp}

This section introduces two exact MILP models for sound edge filtering. A lexicographic model returns a minimum sound DFG (an MWMF-DFG), and a fixed-budget model maximises the weight for a prescribed number of edges. Both select edges by binary variables and enforce soundness by two single-commodity flows on the selected edges. In the first flow, the source sends one unit to every other vertex, and in the second, every vertex sends one unit to the sink.
A DFG is called optimal below when the solver proves its optimality within the solver's tolerances and the solution is verified independently (Section~\ref{sec:setup_env}).

\subsection{Two-flow soundness constraints}
\label{sec:twoflow}

Let $G=(V,E)$ be the full DFG of a log, and let $M=|V|-1$ be the number of vertices other than $\src$, which is also the number of vertices other than $\snk$. The flow $f$ starts at $\src$ with $M$ units, one for every other vertex, and the flow $g$ brings $M$ units to $\snk$, one from every other vertex. For every edge $e\in E$ introduce a binary selection variable $x_e$ and two continuous flow variables $f_e,g_e\ge0$, the amounts of $f$ and $g$ on $e$. The vectors of these amounts over all edges are written $f=(f_e)_{e\in E}$ and $g=(g_e)_{e\in E}$. The constraints are
\begin{align}
0\le f_e\le M\,x_e,\qquad 0\le g_e\le M\,x_e, &&\forall e\in E, \label{eq:link}\\
\sum_{e\in\outset{u}} f_e-\sum_{e\in\inset{u}} f_e
=\begin{cases} M,& u=\src,\\ -1,& u\neq \src,\end{cases} &&\forall u\in V, \label{eq:fcons}\\
\sum_{e\in\outset{u}} g_e-\sum_{e\in\inset{u}} g_e
=\begin{cases} 1,& u\neq \snk,\\ -M,& u=\snk,\end{cases} &&\forall u\in V. \label{eq:gcons}
\end{align}
The model has $|E|$ binary and $2|E|$ continuous variables, $2|V|$ flow-conservation equations and $2|E|$ linking constraints.

\begin{proposition}[Flow exactness]
\label{prop:flow}
For $x\in\{0,1\}^{E}$, let $G_x=(V,\{e:x_e=1\})$ be the filtered DFG of the edges selected by $x$. Then constraints \eqref{eq:link}--\eqref{eq:gcons} admit flows $f,g$ if and only if $G_x$ is sound.
\end{proposition}
\begin{proof}
If $G_x$ is sound, every $v\neq\src$ has a simple path $P_v$ from $\src$ in $G_x$. Let $f_e$ be the number of these $M$ paths that use $e$. Then $f$ satisfies \eqref{eq:link} and \eqref{eq:fcons}. The flow $g$ is built in the same way from simple paths from every $v\neq\snk$ to $\snk$.
Conversely, suppose that the set $U$ of vertices not reachable from $\src$ in $G_x$ is not empty. Then $\src\notin U$, and no selected edge enters $U$, so $f_e=0$ on all edges into $U$. Summing \eqref{eq:fcons} over $U$ gives $-|U|<0$ on the right, whereas the left-hand side equals the flow leaving $U$, which is non-negative, a contradiction. Hence every vertex is reachable from $\src$, and the same argument for $g$ in the reversed graph shows that every vertex reaches $\snk$.
\end{proof}
By Proposition~\ref{prop:flow}, a binary $x$ satisfies \eqref{eq:link}--\eqref{eq:gcons} exactly when its edge set belongs to $\Fss(G)$. Only $x$ needs to be integral. The flows $f$ and $g$ certify reachability and may be continuous.

\paragraph{Example (continued)}
In the illustrative example (Section~\ref{sec:running}), $|V|=11$, so $M=10$. The minimum sound DFG (Fig.~\ref{fig:running}c) consists of the paths $\langle\src,A,B,E,I,\snk\rangle$ and $\langle\src,D,C,F,G,H,\snk\rangle$. The source sends five units into each path, and every vertex keeps one unit and passes the rest on, for example $f_{(\src,A)}=5$ and $f_{(A,B)}=4$. The flow $g$ collects one unit from every vertex other than $\snk$ and delivers ten units to $\snk$, five along each path. The edge $(H,\snk)$ carries no unit of $f$, but $g$ needs it.

\paragraph{Degree cuts}
The models additionally impose
\begin{equation}
\sum_{e\in\outset{u}} x_e\ge1\quad\forall u\in V\setminus\{\snk\},\qquad
\sum_{e\in\inset{u}} x_e\ge1\quad\forall u\in V\setminus\{\src\}.
\label{eq:degree}
\end{equation}
In words, every vertex other than $\snk$ has at least one selected outgoing edge, and every vertex other than $\src$ at least one selected incoming edge. Every sound DFG satisfies this, so the cuts do not change the set of feasible solutions, but they make the model faster to solve. A~MILP solver first solves the LP relaxation, the linear program in which every $x_e$ may take any value between $0$ and $1$, and uses its optimum as a bound. In this relaxation, the linking constraints \eqref{eq:link} let an edge that carries one unit of flow be selected with only $x_e=1/M$, so the bound is weak. The cuts require the selected values into and out of every vertex to sum to at least one, which strengthens the bound but does not ensure soundness on its own, e.g.\ two vertices $u,v$ joined only by $(u,v)$ and $(v,u)$ satisfy them but are not reachable from $\src$.

\subsection{Lexicographic model}
\label{sec:direct}

Let $\Lambda=\Wfull+1$. The model
\begin{equation}
\min\ \Phi(x)=\sum_{e\in E}\big(\Lambda-\omega(e)\big)x_e
\quad\text{subject to}\quad \eqref{eq:link}\text{--}\eqref{eq:degree},\ x\in\{0,1\}^{E},
\label{eq:direct}
\end{equation}
returns a minimum sound DFG. It is called lexicographic because it optimises two objectives in a fixed order, first the number of edges and then the weight. For the edge set $E'$ selected by $x$, $\Phi(x)=\Lambda|E'|-W(E')$. Since $W(E')\le\Wfull<\Lambda$, one more edge always costs more than any gain in weight, so fewer edges always win, and among edge sets of equal size, minimising $\Phi$ maximises the weight. In the illustrative example, $\Wfull=223$, so $\Lambda=224$, and the minimum sound DFG, with $k_{\min}=11$ edges and weight $160$, has $\Phi=224\cdot11-160=2304$. By default, solvers stop when the relative gap, the relative distance between the best solution found and the bound, falls below a small tolerance $\varepsilon$, such as $10^{-4}$.
Since $\Phi$ is close to $\Lambda k_{\min}$, such a tolerance allows a loss of weight of up to about $\varepsilon k_{\min}\Wfull$, which grows with the size of the DFG and the total weight of the log.
The model is therefore solved with a zero gap. Size and weight are optimised in one model because this is faster than solving the size first and the weight second (as measured in Section~\ref{sec:rq1}).

\subsection{Fixed-budget model and frontier}
\label{sec:fixedk}

For an edge budget $k$, let $\Sk(G)=\{E'\in\Fss(G):|E'|=k\}$ be the subfamily of sound edge sets of $G$ with exactly $k$ edges (Section~\ref{def:dfg_soundness}). For $k_{\min}\le k\le|E|$, where $\Sk(G)$ is not empty (Proposition~\ref{prop:frontier}(a)), let $\OPT(k)\in\arg\max_{E'\in\Sk(G)}W(E')$ be one of them with the largest weight, and let $W^{*}(k)=W(\OPT(k))$ denote this weight, the largest that a sound DFG with $k$ edges can retain. The model maximises $\sum_e\omega(e)x_e$ subject to $\sum_e x_e=k$, \eqref{eq:link}--\eqref{eq:degree} and $x\in\{0,1\}^{E}$. The exact frontier is $\{(k,W^{*}(k)) : k_{\min}\le k\le|E|\}$, computed here for the budgets of a window $[k_{\min},k_{\max}]$ (Section~\ref{sec:pareto}).

\begin{proposition}[Structure of the frontier]
\label{prop:frontier}
The frontier of $G$ and its minimum size have the following properties.
\begin{enumerate}[label=(\alph*),leftmargin=*,nosep]
\item A budget $k$ is feasible, $\Sk(G)\neq\emptyset$, if and only if $k_{\min}\le k\le|E|$, and $\OPT(k_{\min})$ is an MWMF-DFG.
\item $W^{*}$ is strictly increasing on $[k_{\min},|E|]$, so every point of the frontier is Pareto-optimal, that is, a sound DFG with fewer than $k$ edges always retains less weight than $W^{*}(k)$.
\item $k_{\min}\ge|V|-1$, with equality if and only if $G$ has a Hamiltonian path from $\src$ to $\snk$.
\item Every inclusion-minimal sound DFG, and every DFG returned by one of the five heuristics of Section~\ref{sec:heuristics}, has at most $2(|V|-1)\le 2k_{\min}$ edges, so each heuristic is a 2-approximation of $k_{\min}$.
\end{enumerate}
\end{proposition}
\begin{proof}
(a)~Adding an edge to a sound edge set keeps it sound, so edges can be added to a minimum one up to every $k\le|E|$. Below $k_{\min}$, no sound set exists. $\OPT(k_{\min})$ is an MWMF-DFG by definition.

(b)~For $k<|E|$, adding any further edge to $\OPT(k)$ gives a sound set with $k+1$ edges and, as weights are positive, a larger weight. So $W^{*}(k)<W^{*}(k+1)$.

(c)~Every vertex other than $\src$ needs an incoming edge and every vertex other than $\snk$ an outgoing one, so $k_{\min}\ge|V|-1$. With exactly $|V|-1$ edges, every vertex other than $\src$ has in-degree one and every vertex other than $\snk$ out-degree one, so the graph is a $\src$--$\snk$ path plus possibly disjoint cycles, which soundness excludes. Conversely, a Hamiltonian $\src$--$\snk$ path is sound.

(d)~An inclusion-minimal sound DFG contains an out-tree that reaches every vertex from the source and an in-tree that brings every vertex to the sink, each with $|V|-1$ edges. Their union is sound, so by minimality the DFG has no other edges. G, TWE+G and SMf+G apply Greedy last and thus return inclusion-minimal DFGs, and TWE returns the union of two such trees. SMf keeps one incoming edge for every vertex other than the source and one outgoing edge for every vertex other than the sink, so it also keeps at most $2(|V|-1)$ edges. Finally, $2(|V|-1)\le 2k_{\min}$ by (c).
\end{proof}
Computing $k_{\min}$ is NP-hard. Splitting a vertex of a strongly connected graph without self-loops into $\src$, with its outgoing edges, and $\snk$, with its incoming edges, gives the full DFG of some log. Its $k_{\min}$ is the size of a minimum spanning strong subgraph of that graph (Section~\ref{sec:related_sound}), which is NP-hard to compute~\cite{khuller1995approximating}. By Proposition~\ref{prop:frontier}(a), the fixed-budget variant is NP-hard too, as deciding whether a budget is feasible finds $k_{\min}$ by bisection.

\begin{proposition}[Non-nestedness]
\label{prop:nested}
Optimal edge sets are not nested in general. For some DFGs $G$ and budgets $k$, no optimum at $k+1$ contains an optimum at $k$. On such a DFG, no nested family of filtered DFGs, in which each DFG contains every smaller one, retains $W^{*}(k)$ at every budget. In particular, no family produced by a frequency threshold does.
\end{proposition}
\begin{proof}
In the illustrative example, the optima at $k=13$ and $14$ are unique (by enumeration), and $\OPT(14)$ replaces $(C,F)$ of $\OPT(13)$ by $(A,F)$ and $(C,E)$. A nested family that retains $W^{*}$ at both budgets would need $\OPT(13)\subset\OPT(14)$. Lowering a frequency threshold only adds edges, so the DFGs obtained with a threshold form a nested family.
\end{proof}

\paragraph{Alternative optima}
Several edge sets can reach $W^{*}(k)$. They are enumerated with no-good cuts~\cite{balas1972canonical} excluding prior solutions. After the $q$th optimum $E^{(q)}$ is found, the constraint
\begin{equation}
\sum_{e\in E^{(q)}} x_e\le k-1
\label{eq:nogood}
\end{equation}
excludes exactly this edge set, and the fixed-budget model is solved again until the optimal weight drops below $W^{*}(k)$. The enumeration lists at most ten optima. It stops when it finds an eleventh or after $600$\,s.
No enumeration reached the time limit, so ``$>10$'' means more than ten optima.

When a budget has several optima, one of them is reported, and it is called the \emph{canonical optimum} below. To choose it, every edge receives a fixed pseudo-random score, which is computed deterministically from the names of its two vertices and is therefore the same in every run.\footnote{The score is derived with the hash function SHA-256 from the names of the two vertices.} The canonical optimum is the optimum with the largest sum of the scores of its edges. If the enumeration has listed all optima, it is picked from this list. Otherwise, one more solve maximises the sum of the scores, a linear objective, over all sound edge sets with $k$ edges and weight $W^{*}(k)$. The choice therefore depends neither on the solver nor on the input order. As the score does not take fitness or precision into account, the choice does not bias the comparison between the optimal DFGs and the heuristics in either direction. Where several optima exist, the quality measures are also reported as ranges over the optima found.

\subsection{Heuristic gaps}
\label{sec:benchmarks}

A heuristic DFG $H=(V,E_H)$, of size $k_H=|E_H|$, can differ from the optimum in two ways, which define the two heuristic gaps. Its \emph{excess size} is
\[
\Delta_E(H)=k_H-k_{\min},
\]
and, with $W_H=W(E_H)$, its \emph{selection loss} at its own size, the share of the optimal weight that it gives up, is
\[
\gap_W(H)=\frac{W^{*}(k_H)-W_H}{W^{*}(k_H)}.
\]
$\Delta_E$ is an excess only under the fewest-edges objective of~\cite{chapelacampa2022efficient}, whereas $\gap_W$ does not depend on it. The selection loss extends the secondary objective of~\cite{chapelacampa2022efficient}, the largest weight among the DFGs of minimum size, to the size that each heuristic returns. It thus measures how well a heuristic meets this objective at its own size. In the illustrative example, the Greedy-pruned DFG has $\Delta_E=12-11=1$ and $\gap_W=(180-148)/180\approx18\%$, and TWE has $\Delta_E=3$ and $\gap_W=(202-193)/202\approx4.5\%$. For the trace fitness $F$ (Section~\ref{sec:quality}) and a knee $k^{*}$ ($k^{*}_{3}$ or $k^{*}_{4}$, Section~\ref{sec:pareto}), the difference between the knee DFG and $H$ splits into two terms:
\[
F\big(\OPT(k^{*})\big)-F(H)=\underbrace{\big[F\big(\OPT(k_H)\big)-F(H)\big]}_{\text{selection}}+\underbrace{\big[F\big(\OPT(k^{*})\big)-F\big(\OPT(k_H)\big)\big]}_{\text{budget shift}}.
\]
The selection term compares edge sets of the same size. The budget shift is the effect of moving from the heuristic's size to the knee, and it is zero where $k^{*}=k_H$.

\subsection{Knee and knee windows}
\label{sec:pareto}

\paragraph{Knee}
The knee is the budget beyond which additional edges add much less weight. It is located with the basic form of Kneedle~\cite{satopaa2011finding}, which takes the point of the frontier farthest above the chord that joins the ends of the window. Kneedle usually smooths a noisy curve first, which is not needed here, because the frontier is exact. With the window $[k_{\min},k_{\max}]$, defined below, normalised to the unit square,
\[
\tilde k=\frac{k-k_{\min}}{k_{\max}-k_{\min}},\qquad
\tilde W(k)=\frac{W^{*}(k)-W^{*}(k_{\min})}{W^{*}(k_{\max})-W^{*}(k_{\min})},\qquad
d(k)=\tilde W(k)-\tilde k,
\]
the knee is $k^{*}=\arg\max_{k}d(k)$. Here $d(k)$ is how far the point of budget $k$ lies above the chord. After the normalisation, the ends of the window are $(0,0)$ and $(1,1)$, so the chord is the diagonal of the unit square. The knee is computed in exact rational arithmetic, with ties broken towards the smaller budget. No knee is reported when no point lies above the chord.

\begin{proposition}[Knee and mean gain]
\label{prop:knee}
Let $k_{\min}<k_{\max}$, let $\delta(k)=W^{*}(k)-W^{*}(k-1)$ be the marginal gain at budget $k$, and let $\mu=\big(W^{*}(k_{\max})-W^{*}(k_{\min})\big)/(k_{\max}-k_{\min})$ be the mean gain of the window, which is the slope of the chord. For every budget $k>k_{\min}$ of the window, $d(k)>d(k-1)$ if and only if $\delta(k)>\mu$, that is, the frontier moves away from the chord exactly at the budgets whose gain exceeds the mean gain. The frontier is concave on the window if the gains $\delta(k)$ do not increase with $k$. If $W^{*}$ is concave on the window and not linear, that is, if not all gains are equal, the knee is the largest budget $k$ with $\delta(k)>\mu$.
\end{proposition}
\begin{proof}
By definition, $d(k)-d(k-1)=\big(\delta(k)-\mu\big)/\big(W^{*}(k_{\max})-W^{*}(k_{\min})\big)$, with a positive denominator by Proposition~\ref{prop:frontier}(b), so $d$ increases exactly where $\delta(k)>\mu$. The gains in the window have the mean $\mu$, and they are not all equal, so at least one of them exceeds $\mu$. On a concave frontier the gains do not increase, so the budgets with $\delta(k)>\mu$ come first in the window. Let $m$ be the last of them. Then $d$ increases up to $m$ and does not increase after it, so $d$ attains its maximum at $m$, and by the tie-breaking rule $k^{*}=m$.
\end{proof}

\paragraph{Locating the knee with few solves}
Proposition~\ref{prop:knee} also shows that the knee can be found without computing the whole window. The mean gain $\mu$ needs only $W^{*}(k_{\min})$ and $W^{*}(k_{\max})$, and on a concave frontier the budgets with $\delta(k)>\mu$ form an initial segment of the window. Its last budget is found by bisection over $k$. Each step decides whether $\delta(k)>\mu$ with two fixed-budget solves, at $k-1$ and at $k$. In total, at most about $2+2\log_2(k_{\max}-k_{\min})$ solves are needed, fewer when steps share a solve, instead of the $k_{\max}-k_{\min}+1$ solves of the whole window. On a frontier that is not concave, the bisection may stop at another budget where the gain crosses $\mu$, so its result is checked against the whole window (Section~\ref{sec:knees}).

\paragraph{Knee windows}
The knee depends on the window in which it is searched. A window extending to $|E|$ would include the long, flat tail of light edges at the end of the frontier, which would largely determine the slope of the chord. Two windows are therefore used.
Both start at $k_{\min}$, are defined from $|V|$, $|E|$ and $k_{\min}$ alone, and differ in how dense a DFG they admit. The first, the \emph{sparse window}, is a convention for sparse, readable DFGs and ends at $k_{\max}^{(3)}=\min\big(|E|,\ \max(\lfloor1.5|V|\rfloor,\ k_{\min}+5)\big)$.
The bound $\lfloor1.5|V|\rfloor$ caps the mean degree $2k/|V|$ at $3$, on average one incident edge per activity above a plain sequence (degree $2$). A higher degree of model elements is associated with models that are harder to understand and contain more errors~\cite{mendling2010seven}. In models of equal size, the understanding falls as the density and the mean degree of the routing elements grow~\cite{reijers2011study}. Neither work gives a threshold for DFGs, so the value $3$ is a convention, not a property of the problem. The term $k_{\min}+5$ guarantees at least six budgets when $|E|\ge k_{\min}+5$ (and exceeds the bound $\lfloor1.5|V|\rfloor$ only on UTI Cases). The second, the \emph{wide window}, is structural and ends at $k_{\max}^{(4)}=\min\big(|E|,\ 2(|V|-1)\big)$, which keeps the mean degree below $4$. The superscripts refer to these two bounds on the mean degree.
De Oliveira et al.~\cite{deoliveira2020optimal} likewise allow at most twice as many edges as nodes to keep their process models interpretable.
By Proposition~\ref{prop:frontier}(d), every inclusion-minimal sound DFG and every heuristic DFG has at most $2(|V|-1)$ edges, so a larger sound DFG always contains edges that soundness does not need, and the wide window contains the sizes of all heuristic DFGs. The two windows give two knees, the \emph{sparse knee} $k^{*}_{3}$ and the \emph{wide knee} $k^{*}_{4}$, written $k^{*}$ for either of them. They are taken as two default budgets, and $\OPT(k^{*}_{3})$ and $\OPT(k^{*}_{4})$ are called the \emph{knee DFGs}.

\paragraph{Example (continued)}
In the illustrative example, the sparse window is $11\le k\le16$, and the frontier on it is $\{(11,160),\allowbreak(12,180),\allowbreak(13,194),\allowbreak(14,202),\allowbreak(15,208),\allowbreak(16,213)\}$. The gains $\delta(12),\dots$, $\delta(16)$ are 20, 14, 8, 6 and 5, with mean $\mu=(213-160)/5=10.6$. The frontier is concave, so by Proposition~\ref{prop:knee} the knee is $k^{*}_{3}=13$, the last budget with $\delta(k)>\mu$, as $\delta(13)=14>\mu>\delta(14)=8$ (Fig.~\ref{fig:running}b). The wide window is the whole frontier, $11\le k\le20$, with $\mu=(223-160)/9=7$. The frontier is concave there as well (Fig.~\ref{fig:running}b), and $\delta(14)=8>\mu>\delta(15)=6$, so $k^{*}_{4}=14$.
All optima from $k=11$ to $16$ are unique, and $\OPT(k)\not\subseteq\OPT(k+1)$ for $k=11$, $13$ and $15$, so no procedure that only adds edges, such as lowering a threshold, can trace them.
\section{Experimental Setup}
\label{sec:setup}

This section describes the event logs and heuristic DFGs, the quality measures, the statistical analysis and the implementation.

\subsection{Event logs and heuristic DFGs}
\label{sec:setup_logs}
\label{sec:setup_heuristics}

The experiments use the 13 public real-life event logs of~\cite{chapelacampa2022efficient}, from healthcare, public administration, finance, procurement, IT service management, travel administration and medical training. They were selected from the 4TU collection of real-life event logs by the criteria given in~\cite[Section~6.1]{chapelacampa2022efficient}, and the characteristics of the logs and of their full DFGs are given in~\cite[Table~2]{chapelacampa2022efficient}. All optimisations start from the full DFGs released with~\cite{chapelacampa2022efficient}, and the logs serve only to evaluate the filtered DFGs.
A plain frequency threshold does not guarantee a sound DFG, so it does not solve sound edge filtering, and the comparison is limited to the five heuristics of~\cite{chapelacampa2022efficient}.
As self-loops are excluded (Section~\ref{sec:logs_dfgs}), $|E|$ in Tables~\ref{tab:mwm_dfg_comparison} and~\ref{tab:pareto_summary} is smaller than in~\cite[Table~2]{chapelacampa2022efficient}, which counts them, for logs with self-loops. The DFGs released with~\cite{chapelacampa2022efficient} contain no self-loops, and, as there, the filtered DFGs are evaluated without them. Directly repeated activities, which form self-loops, occur in \LoopLogsN{} of the 13 logs, in \LoopTraceShareMin--\LoopTraceShareMax{} of their traces (all traces of BPIC 2017). Since the DFGs have no self-loops, these repetitions count as deviations in the alignments.
As a robustness check (Section~\ref{sec:threats}), every self-loop observed in the log is added back to each filtered DFG, which never affects soundness, and the comparisons are repeated.

G, TWE and TWE+G are re-implemented in Python, as part of the open-source pipeline of this paper,\footnote{\url{https://github.com/kluza/exact-dfg-filtering} (see the Data availability statement).} with the same tie-breaking as the original Kotlin code, and reproduce the released DFGs of~\cite{chapelacampa2022efficient} edge for edge on all 13 logs. SMf is re-implemented as well, and this implementation is used for the illustrative example. On the real-life logs, however, the released SMf graphs are used, as Split Miner breaks ties between equally wide paths in an order that depends on the run of the Java Virtual Machine. 
Because of these ties, neither the re-implementation nor a new run of the original code is guaranteed to reproduce the released graphs edge for edge, and only these graphs keep the results directly comparable with~\cite{chapelacampa2022efficient}.
The re-implemented Greedy applied to them reproduces the released SMf+G graphs. The results for SMf and SMf+G thus refer to one of possibly several equally valid SMf graphs.

\subsection{Quality measures}
\label{sec:quality}

As in~\cite{chapelacampa2022efficient}, the filtered DFGs are evaluated by two measures that are standard in process mining~\cite{buijs2014quality,carmona2018conformance}. Fitness measures how much of the behaviour of the log the DFG can replay, and precision penalises behaviour that the DFG allows but the log does not show.

\paragraph{Fitness}
Fitness is computed from optimal alignments~\cite{adriansyah2011}, one per variant, with the DFG alignments of pm4py~\cite{berti2019pm4py}, its standard costs and the activity name as the event classifier. The fitness of a trace is one minus the cost of its optimal alignment divided by the cost of its worst alignment (no synchronous moves), and the trace fitness $F$ of a DFG is the mean fitness over the cases of the log. The classifier is the same for all DFGs compared here and matters only on BPIC 2012 and BPIC 2017, whose DFGs merge several lifecycle transitions of an activity. The activity name is used because the released DFGs are built with it. 
The log-level fitness, one minus the ratio of the total costs of the optimal and the worst alignments, and a classifier that also includes the lifecycle transition serve as robustness checks (Section~\ref{sec:threats}).

\paragraph{Precision}
Precision $P_{\text{ent}}$ is the entropy-based precision~\cite{polyvyanyy2020monotone} in its variant with partial matching~\cite{kalenkova2020}, computed with Entropia~1.7 on the state machine of the DFG, with up to three skipped events. It compares the entropy of the behaviour shared by the log and the DFG with that of all behaviour of the DFG, and it is $0$ if they share none. Entropia computes the entropies numerically from a random start vector, and as repeated runs gave different values, this step was replaced by a deterministic computation, checked against mathematical bounds. With limits of 6\,000 states per automaton and 4\,h per DFG, precision is computed for 7 logs (UTI Cases, Road Traffic Fines, Sepsis Cases, Hospital Billing, BPIC 2012, CCC 2019 and BPIC 2020). On the other 6, Entropia does not finish within 4\,h, as in~\cite{chapelacampa2022efficient}.

\subsection{Statistical analysis}
\label{sec:setup_stats}

Following~\cite{demsar2006statistical,benavoli2016should}, an optimal DFG is compared with each heuristic by an exact two-sided Wilcoxon signed-rank test over the 13 logs, with Holm's correction~\cite{holm1979simple} within each family of tests defined below. The correction holds under any dependence between the tests, such as heuristics that share the Greedy step. Zero differences are dropped, ties get midranks, and the effect size is the matched-pairs rank-biserial correlation $r_{\text{rb}}$~\cite{kerby2014simple}. Two families of comparisons are tested on trace fitness. The first compares the optimal DFG at the size of each heuristic with that heuristic (RQ3, five comparisons). The second compares the two knee DFGs $\OPT(k^{*}_{3})$ and $\OPT(k^{*}_{4})$ with each heuristic (RQ5, ten comparisons). Counts over the 65 pairs of a log and a heuristic are only descriptive, since G, TWE+G and SMf+G return almost the same DFGs and the pairs are therefore not independent. $\OPT(k_{\min})$ is reported without tests, as a baseline. Precision is likewise reported without tests. With 7 pairs, the smallest two-sided $p$-value of the test is $2/2^7\approx0.016$, above $0.05/5$, the smallest threshold of Holm's correction for five comparisons, so no difference could be significant.

\subsection{Implementation and environment}
\label{sec:setup_env}

All models are solved with HiGHS~1.15.1~\cite{huangfu2018highs}, with one thread, a fixed seed and zero gaps. Each solution is checked independently of the solver. The selection must be integral (every $x_e$ within $10^{-6}$ of $0$ or $1$), the selected edges must form a sound DFG, and the recomputed objective must match. Since all data are integers, a solution less than $1$ from the dual bound, the bound that the solver proves, is optimal. 
For the lexicographic model, whose objective coefficients are as large as $\Wfull$, a weight difference of $1$ is a tiny relative change of the objective, so $W^{*}(k_{\min})$ is also confirmed by the fixed-budget model at $k_{\min}$, whose coefficients are only the edge weights.

Solve times are measured for the lexicographic model, the first stage of the two-stage alternative (objective $\sum_e x_e$) and the fixed budgets $k_{\min}$ and $k^{*}_{3}$, with and without the degree cuts: one warm-up run and ten timed runs of \texttt{Highs.run()}, each with a time limit of 1\,800\,s. A configuration stops once its timed runs exceed 7\,200\,s, but not before three runs. If any run, including the warm-up, reaches the time limit, the configuration stops and this time is reported as a lower bound, marked ``$\geq$''. The reported time is the median.
 The heuristics G, TWE, TWE+G and SMf+G are timed in the same way (median of ten timed runs after one warm-up run), each run measured by its elapsed time.
SMf is not timed, as its graphs are read from the files released with~\cite{chapelacampa2022efficient} (Section~\ref{sec:setup_heuristics}), so the time of SMf+G covers only its Greedy step. In~\cite[Table~6]{chapelacampa2022efficient}, SMf takes under 0.5\,s on every log. Unlike in~\cite{chapelacampa2022efficient}, the times exclude reading the log, and after removing an edge $(u,v)$, Greedy only checks that $v$ is still reachable from $\src$ and $u$ still reaches $\snk$, which, as the DFG was sound before, is equivalent to soundness and thus gives the same DFGs faster.
The frontier time of a log is the total time of the solves of a knee window, the lexicographic solve at $k_{\min}$ and one fixed-budget solve for every further budget, each measured once. The bisection time counts only the solves that the bisection needs.
All computations ran on a MacBook Air with an Apple M2 chip and 8\,GB of memory, under macOS~26.5, with Python~3.14, pm4py~2.7.23.11 and Entropia~1.7 on Java~17. The pipeline of this paper computes the values in the tables and figures from the released input files and checks the inputs and every result on each run.
\section{Results}
\label{sec:experiments}

This section reports the results for the five research questions. Each subsection begins with a short answer and then presents the measurements behind it.

\subsection{RQ1: Exact solutions and solve times}
\label{sec:rq1}

\begin{table*}[htbp]
\centering
\caption{Solve times of the exact models, in ms (median of 10 runs; the largest standard deviation is 0.8\% of its mean). Lex: lexicographic model~\eqref{eq:direct}; $\sum_e x_e$: fewest edges only; Two-stage: $\sum_e x_e$ followed by the fixed budget $k_{\min}$; $k = k_{\min}$, $k = k^*_3$: fixed-budget model at $k_{\min}$ and at the sparse knee; ($n$ = \dots): number of runs, if fewer than 10. Cuts speed-up: summed median time of Lex, $k = k_{\min}$ and $k = k^*_3$ without the degree cuts over that with them ($\geq$: a run without the cuts reached the time limit). LP gap: $k_{\min} - z_{\text{LP}}$, in edges, with $z_{\text{LP}}$ the optimum of the LP relaxation of the minimum-size model; below 1, the bound rounds up to $k_{\min}$.}
\label{tab:runtime_benchmark}
\resizebox{\ifdim\width>\textwidth\textwidth\else\width\fi}{!}{%
\begin{tabular}{lrrrrrrrr}
\toprule
& \multicolumn{5}{c}{Degree cuts, gap 0: time (ms)} & Cuts & \multicolumn{2}{c}{LP gap} \\
\cmidrule(lr){2-6} \cmidrule(lr){8-9}
Dataset & Lex & $\sum_e x_e$ & $k = k_{\min}$ & Two-stage & $k = k^*_3$ & speed-up & no cuts & cuts \\
\midrule
UTI Cases & 4 & 9 & 4 & 13 & 4 & 2.1$\times$ & 12.73 & 0 \\
Road Traffic Fines & 11 & 105 & 6 & 111 & 10 & 3.8$\times$ & 8.42 & 0 \\
Sepsis Cases & 18 & 185 & 11 & 196 & 13 & 5.4$\times$ & 15.35 & 0 \\
Hospital Billing & 60 & 227 & 12 & 239 & 49 & 2.9$\times$ & 15.53 & 0 \\
BPIC 2012 & 95 & 134 & 32 & 166 & 12 & 4.3$\times$ & 20.44 & 1.00 \\
BPIC 2017 & 209 & 320 & 184 & 505 & 13 & 2.9$\times$ & 23.26 & 0 \\
CCC 2019 & 26 & 239 & 15 & 254 & 11 & 8.1$\times$ & 24.03 & 0 \\
BPIC 2014 & 755 & 1\,045 & 1\,195 & 2\,240 & 1\,034 & 2.7$\times$ & 37.70 & 0.95 \\
BPIC 2018 & 889 & 1\,225 & 1\,135 & 2\,360 & 2\,682 & 1.7$\times$ & 38.38 & 0 \\
BPIC 2019 & 533 & 1\,349 & 269 & 1\,618 & 51 & 7.4$\times$ & 39.79 & 0 \\
BPIC 2020 & 1\,062 & 1\,315 & 103 & 1\,418 & 59 & 2.2$\times$ & 50.96 & 0 \\
BPIC 2015 (Mun.\ 1) & 68\,588 & 936\,384 {\scriptsize($n$ = 8)} & 12\,048 & 948\,432 {\scriptsize($n$ = 8)} & 9\,925 & $\geq$\,22.4$\times$ & 403.24 & 1.00 \\
BPIC 2011 (Hospital Log) & 1\,059 & 25\,755 & 867 & 26\,622 & 763 & 23.6$\times$ & 819.05 & 0 \\
\bottomrule
\end{tabular}%
}
\end{table*}

All instances are solved to proven optimality. The lexicographic model needs under one second on \TimeLexUnderOne{} of the 13 logs and at most \TimeLexMax\,s, on BPIC 2015 (Table~\ref{tab:runtime_benchmark}). Two choices make this fast. The degree cuts turn a weak bound of the LP relaxation into one that rounds up to $k_{\min}$ on \LpCutsTightN{} of the 13 logs, all but BPIC 2012 and BPIC 2015. Without them, the lexicographic model on BPIC 2015 is not solved within 1\,800\,s. Optimising size and weight in one model is faster than in two stages on every log, by a factor of \TimeTwoStageRatioMin{} to \TimeTwoStageRatioMax{} (Two-stage over Lex in Table~\ref{tab:runtime_benchmark}), because the weights in $\Phi$ break the ties among the many edge sets of equal size.
The frontier is cheap to compute except on the two largest logs. On the \FrontSmallN{} logs with at most \FrontSmallMaxVertices{} vertices, one budget takes a median of \FrontSolveSmallMedianAll\,s and at most \FrontSolveSmallMax\,s, and the whole sparse window at most \FrontWindowTotalSmallMax\,s (Table~\ref{tab:pareto_summary}). On BPIC 2011 and BPIC 2015, the sparse window takes \FrontWindowTotalBpicEleven\,s and about \FrontWindowHoursBpicFifteen\,h. Bisection, however, finds each knee of BPIC 2015 with at most \BisectSolvesFourBpicFifteen{} solves, within 7\,min. The four timed heuristics take under 1\,s on every log.

\subsection{RQ2: Heuristic gaps}
\label{sec:rq2}
\label{sec:error_decomposition}

\begin{table*}[htbp]
\centering
\caption{Sizes of the heuristic DFGs \cite{chapelacampa2022efficient} and of the minimum sound DFG; $|E|$ without self-loops; every edge is counted once. Optima: number of minimum sound DFGs ($>$: more than ten optima; enumeration stopped). $\Delta E$: excess size of the smallest heuristic DFG (its number of edges minus $k_{\min}$).}
\label{tab:mwm_dfg_comparison}
\resizebox{\ifdim\width>\textwidth\textwidth\else\width\fi}{!}{%
\begin{tabular}{lrrrrrrrrrrrr}
\toprule
\multirow{2}{*}{Dataset} & \multicolumn{2}{c}{Full DFG} & \multicolumn{5}{c}{Heuristics \cite{chapelacampa2022efficient} ($|E|$)} & \multicolumn{3}{c}{Minimum sound DFG (MILP)} & \multirow{2}{*}{$\Delta E$} & \multirow{2}{*}{$\Delta E / k_{\min}$} \\
\cmidrule(lr){2-3} \cmidrule(lr){4-8} \cmidrule(lr){9-11}
 & $|V|$ & $|E|$ & G & TWE & TWE+G & SMf & SMf+G & $k_{\min}$ & $W^*(k_{\min})$ & Optima & & \\
\midrule
UTI Cases & 12 & 25 & 17 & 17 & 17 & 17 & 17 & 16 & 4\,451 & 1 & $+1$ & 6\% \\
Road Traffic Fines & 13 & 77 & 14 & 17 & 14 & 17 & 14 & 12 & 531\,861 & 1 & $+2$ & 17\% \\
Sepsis Cases & 18 & 130 & 22 & 24 & 22 & 25 & 22 & 18 & 4\,140 & 1 & $+4$ & 22\% \\
Hospital Billing & 20 & 144 & 26 & 30 & 26 & 31 & 26 & 19 & 278\,943 & 1 & $+7$ & 37\% \\
BPIC 2012 & 26 & 130 & 33 & 36 & 33 & 38 & 33 & 26 & 80\,585 & 1 & $+7$ & 27\% \\
BPIC 2017 & 28 & 178 & 37 & 40 & 37 & 41 & 37 & 28 & 419\,134 & 1 & $+9$ & 32\% \\
CCC 2019 & 31 & 146 & 33 & 35 & 32 & 39 & 32 & 30 & 420 & 1 & $+2$ & 7\% \\
BPIC 2014 & 41 & 773 & 65 & 74 & 63 & 74 & 65 & 41 & 149\,852 & 1 & $+22$ & 54\% \\
BPIC 2018 & 43 & 592 & 57 & 70 & 57 & 72 & 57 & 42 & 1\,050\,031 & 1 & $+15$ & 36\% \\
BPIC 2019 & 44 & 517 & 58 & 73 & 58 & 73 & 58 & 43 & 595\,164 & 1 & $+15$ & 35\% \\
BPIC 2020 & 53 & 548 & 76 & 85 & 76 & 85 & 76 & 55 & 17\,335 & 1 & $+21$ & 38\% \\
BPIC 2015 (Mun.\ 1) & 400 & 4\,812 & 496 & 633 & 489 & 675 & 495 & 408 & 11\,021 & 8 & $+81$ & 20\% \\
BPIC 2011 (Hospital Log) & 626 & 4\,124 & 918 & 1\,121 & 924 & 1\,155 & 928 & 824 & 27\,334 & $>$\,10 & $+94$ & 11\% \\
\bottomrule
\end{tabular}%
}
\end{table*}

None of the five heuristics of~\cite{chapelacampa2022efficient} reaches the minimum size on any real-life log, and on all logs but UTI Cases every heuristic retains less weight than the optimum of its own size.
The two kinds of heuristics make opposite trade-offs. TWE and SMf keep a median of \ExcessTWEMedian{} and \ExcessSMfMedian{} more edges than $k_{\min}$ but lose a median of \EqbWGapTWEMedian{} of the optimal weight at their own size. 
The Greedy step removes part of these edges, so the smallest heuristic DFG of a log, always Greedy-pruned, exceeds $k_{\min}$ by \DeltaERelBestMin--\DeltaERelBestMax{} (median \DeltaERelBestMedian, Table~\ref{tab:mwm_dfg_comparison}).
The selection loss, however, roughly triples, to a median of \EqbWGapGMedian{} (Table~\ref{tab:equal_size}), likely because Greedy scans from the lightest edge, so some light edges become indispensable and heavy ones are deleted instead, as in the example of Section~\ref{sec:running}.
On 3 logs (Road Traffic Fines, BPIC 2018 and BPIC 2019), the Greedy-pruned DFGs are even worse than the minimum sound DFG on both criteria of~\cite{chapelacampa2022efficient}, with more edges and less weight. By Proposition~\ref{prop:frontier}(d), no heuristic DFG can exceed twice the minimum size, and the largest ratio is 1.80 (TWE and SMf on BPIC 2014).

\subsection{RQ3: Fitness and precision at equal size}
\label{sec:conformance_results}

\begin{table}[htbp]
\centering
\caption{Optimal DFGs of the same size, $\mathrm{OPT}(k_H)$, against the heuristics of~\cite{chapelacampa2022efficient} on the real-life logs. $\operatorname{gap}_W$: median selection loss of $H$, $(W^*(k_H) - W_H)/W^*(k_H)$; $+/=/-$: numbers of logs on which $\mathrm{OPT}(k_H)$ is better ($+$), tied ($=$) or worse ($-$); $\tilde\Delta F$, $\tilde\Delta P$: median of $\mathrm{OPT}(k_H)$ minus $H$, in percentage points; $r_{\text{rb}}$: matched-pairs rank-biserial correlation; $p_{\text{Holm}}$: Holm-corrected $p$-value of the exact two-sided Wilcoxon signed-rank test (Section~\ref{sec:setup_stats}).}
\label{tab:equal_size}
\footnotesize %
\resizebox{\ifdim\width>\textwidth\textwidth\else\width\fi}{!}{%
\begin{tabular}{lrrrrrrr}
\toprule
& & \multicolumn{4}{c}{Trace fitness, 13 logs} & \multicolumn{2}{c}{$P_{\text{ent}}$, 7 logs} \\
\cmidrule(lr){3-6} \cmidrule(lr){7-8}
Heuristic $H$ & $\operatorname{gap}_W$ & $+/=/-$ & $\tilde\Delta F$ & $r_{\text{rb}}$ & $p_{\text{Holm}}$ & $+/=/-$ & $\tilde\Delta P$ \\
\midrule
G & 30\% & 10/1/2 & $+28$ & $+0.90$ & 0.0073 & 4/1/2 & $+2$ \\
TWE & 10\% & 11/1/1 & $+9$ & $+0.87$ & 0.0073 & 2/1/4 & $-1$ \\
TWE+G & 30\% & 10/1/2 & $+28$ & $+0.92$ & 0.0073 & 5/1/1 & $+3$ \\
SMf & 10\% & 11/1/1 & $+9$ & $+0.95$ & 0.0059 & 3/1/3 & 0 \\
SMf+G & 30\% & 11/1/1 & $+28$ & $+0.97$ & 0.0049 & 5/1/1 & $+4$ \\
\bottomrule
\end{tabular}%
}
\end{table}

\begin{figure*}[tbp]
\centering
\includegraphics[width=\textwidth]{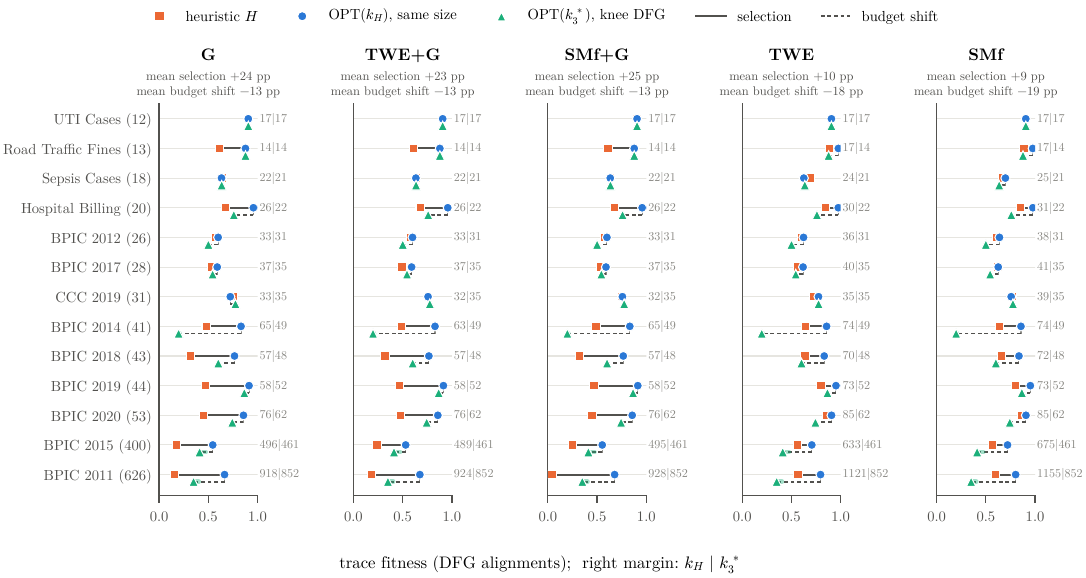}
\caption{Trace fitness of each heuristic $H$, of the optimal DFG of the same size $\OPT(k_H)$ and of the sparse-knee DFG $\OPT(k^{*}_{3})$, with the selection and budget-shift terms (Section~\ref{sec:benchmarks}). Optimal DFGs: canonical optimum; bars: range over the optima found. Rows: logs, ordered by $|V|$ (in brackets).}
\label{fig:decomposition}
\end{figure*}

At equal size, optimal DFGs fit the log better than the heuristics on most logs, in part by construction, since they retain more weight (Section~\ref{sec:threats}). Precision shows no systematic difference.
The fitness difference is significant for each heuristic (Table~\ref{tab:equal_size}), with a median gain of \EqbFitGMedianDiff\,pp against the Greedy-pruned heuristics and \EqbFitTWEMedianDiff\,pp against TWE and SMf.
This gain is the selection term of Section~\ref{sec:benchmarks} (solid segments in Fig.~\ref{fig:decomposition}). To make it concrete, in the illustrative example the fitness of G and of $\OPT(12)$ differs by 26\,pp (0.63 against 0.89), and no trace can be replayed on the DFG returned by Greedy without a deviation (Section~\ref{sec:running}).

\begin{figure*}[tbp]
\centering
\begin{subfigure}{\textwidth}
\centering
\includegraphics[width=\textwidth]{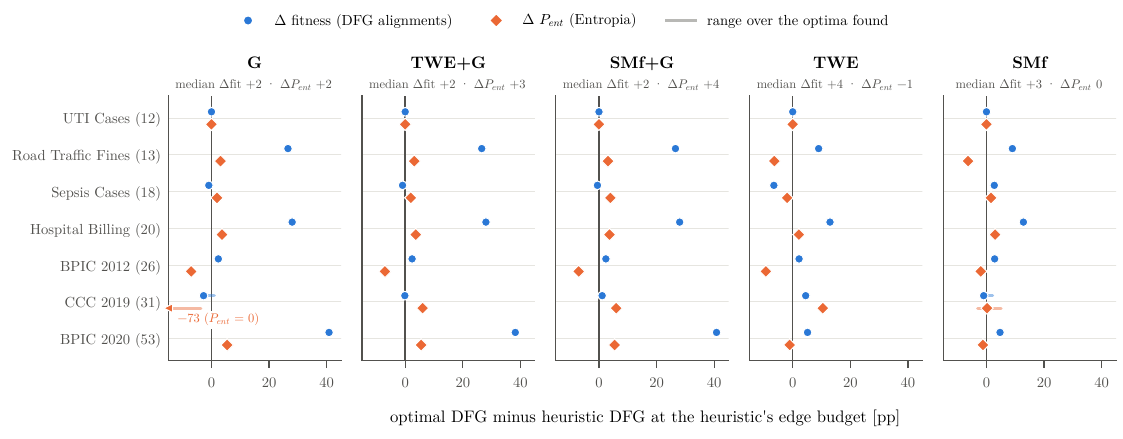}
\caption{7 logs with $P_{\text{ent}}$}
\label{fig:equal_budget_a}
\end{subfigure}

\medskip
\begin{subfigure}{\textwidth}
\centering
\includegraphics[width=\textwidth]{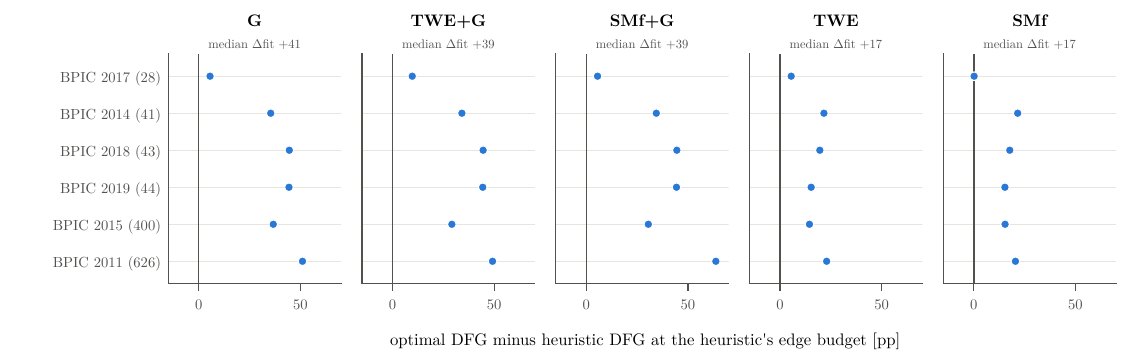}
\caption{6 logs for which $P_{\text{ent}}$ is not computed}
\label{fig:equal_budget_b}
\end{subfigure}
\caption{Difference between the optimal DFG and each heuristic at the heuristic's size: (a)~the 7 logs with $P_{\text{ent}}$; (b)~the other 6, on a wider axis. Rows: logs, ordered by $|V|$ (in brackets). Markers: canonical optimum. The value outside the axis (CCC 2019) is drawn as a triangle at its edge.}
\label{fig:equal_budget}
\end{figure*}

Precision does not show a similar gain, but it is available only for 7 logs, and there the fitness gains are small as well (medians of $+2$ to $+4$\,pp). The large gains (medians of $+17$ to $+41$\,pp) occur on the 6 logs without $P_{\text{ent}}$ (Fig.~\ref{fig:equal_budget}). On the 7 logs, the median $P_{\text{ent}}$ differences lie between $-1$ and $+4$\,pp (Table~\ref{tab:equal_size}). There is thus no systematic gain in precision, and the data cannot show whether precision changes where the fitness gain is large.

Maximum weight does not determine the behaviour of the DFG. On \OptMultiLogsN{} logs, an evaluated budget ($k_{\min}$, a knee or the size of a heuristic) has several optima. The optima found differ in fitness by up to about \OptSpreadFitMax\,pp and in $P_{\text{ent}}$ by up to about 8\,pp, except on CCC 2019, where at the size of G one optimum has $P_{\text{ent}}=0$ and the other 0.69. On \FitNonMonotoneN{} logs, an optimal DFG even fits worse than the optimal DFG of a smaller budget, for example on Sepsis Cases, where $\OPT(24)$ fits worse than $\OPT(k^{*}_{3})=\OPT(21)$ (0.625 against 0.636).
\subsection{RQ4: Frontier and nestedness}
\label{sec:pareto_tradeoffs}

\begin{table*}[htbp]
\centering
\caption{Exact frontier and its knees: $k_{\min}$, the sparse knee $k^*_3$ and the wide knee $k^*_4$ (Section~\ref{sec:pareto}), with the retained weight $W^*(k)/W_{\text{full}}$ (ret.). Budgets solved: number of solves for the whole window and for the bisection; Time: total time of these solves (single runs); $a$ / $b$: sparse / wide window.}
\label{tab:pareto_summary}
\resizebox{\ifdim\width>\textwidth\textwidth\else\width\fi}{!}{%
\begin{tabular}{lrrrrrrrrr}
\toprule
& & & & & & \multicolumn{2}{c}{Budgets solved} & \multicolumn{2}{c}{Time (s)} \\
\cmidrule(lr){7-8} \cmidrule(lr){9-10}
Dataset & $|V|$ & $|E|$ & $k_{\min}$ (ret.) & $k^*_3$ (ret.) & $k^*_4$ (ret.) & window & bisection & window & bisection \\
\midrule
UTI Cases & 12 & 25 & 16 (52\%) & 17 (90\%) & 17 (90\%) & 6 / 7 & 4 / 5 & 0.023 / 0.027 & 0.016 / 0.019 \\
Road Traffic Fines & 13 & 77 & 12 (75\%) & 14 (91\%) & 16 (97\%) & 8 / 13 & 5 / 7 & 0.073 / 0.11 & 0.050 / 0.064 \\
Sepsis Cases & 18 & 130 & 18 (27\%) & 21 (57\%) & 23 (64\%) & 10 / 17 & 6 / 8 & 0.12 / 0.17 & 0.082 / 0.084 \\
Hospital Billing & 20 & 144 & 19 (51\%) & 22 (89\%) & 23 (93\%) & 12 / 20 & 7 / 8 & 0.27 / 0.34 & 0.23 / 0.17 \\
BPIC 2012 & 26 & 130 & 26 (48\%) & 31 (63\%) & 36 (73\%) & 14 / 25 & 7 / 9 & 0.25 / 0.35 & 0.17 / 0.19 \\
BPIC 2017 & 28 & 178 & 28 (53\%) & 35 (81\%) & 37 (85\%) & 15 / 27 & 7 / 10 & 0.63 / 0.77 & 0.29 / 0.33 \\
CCC 2019 & 31 & 146 & 30 (59\%) & 35 (67\%) & 40 (71\%) & 17 / 31 & 8 / 10 & 0.20 / 0.34 & 0.10 / 0.12 \\
BPIC 2014 & 41 & 773 & 41 (31\%) & 49 (58\%) & 55 (68\%) & 21 / 40 & 9 / 10 & 21 / 29 & 10 / 9.4 \\
BPIC 2018 & 43 & 592 & 42 (47\%) & 48 (69\%) & 56 (79\%) & 23 / 43 & 9 / 11 & 50 / 55 & 16 / 23 \\
BPIC 2019 & 44 & 517 & 43 (36\%) & 52 (83\%) & 54 (86\%) & 24 / 44 & 9 / 10 & 3.8 / 4.6 & 1.6 / 0.95 \\
BPIC 2020 & 53 & 548 & 55 (19\%) & 62 (66\%) & 68 (78\%) & 25 / 50 & 9 / 11 & 4.2 / 5.0 & 2.1 / 2.0 \\
BPIC 2015 (Mun.\ 1) & 400 & 4\,812 & 408 (21\%) & 461 (50\%) & 508 (59\%) & 193 / 391 & 15 / 17 & 5\,567 / 8\,039 & 382 / 419 \\
BPIC 2011 (Hospital Log) & 626 & 4\,124 & 824 (22\%) & 852 (58\%) & 916 (75\%) & 116 / 427 & 13 / 17 & 85 / 302 & 10 / 13 \\
\midrule
Median &  &  & (47\%) & (67\%) & (78\%) &  &  & 0.63 / 0.77 & 0.29 / 0.33 \\
Total ($N = 13$) &  &  &  &  &  & 484 / 1\,135 & 108 / 133 &  &  \\
\bottomrule
\end{tabular}%
}
\end{table*}

\begin{figure*}[htbp]
\centering
\includegraphics[width=\textwidth]{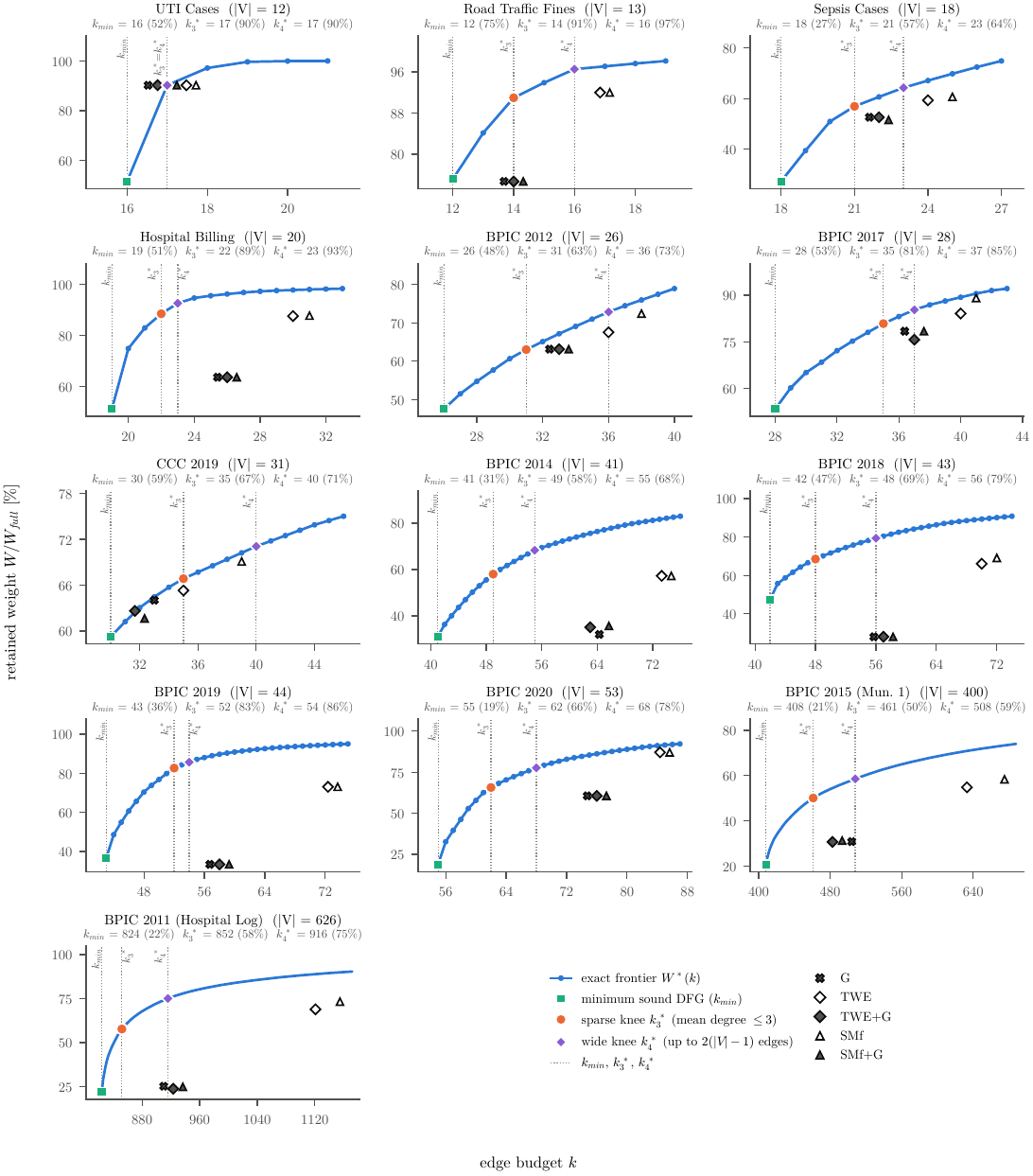} %
\caption{Exact frontier $W^*(k)/\Wfull$ of each log, with $k_{\min}$, the two knees (Section~\ref{sec:pareto}) and the heuristic DFGs at their own sizes. The vertical distance from a heuristic to the frontier is its loss of weight, as a share of $\Wfull$; the vertical axes differ between panels. Percentages in the titles: retained weight.}
\label{fig:pareto_grid}
\end{figure*}

The minimum sound DFG often keeps too little of the log (it retains little of the weight and fits poorly), but a few more edges change that.
Over the 13 logs, it retains \CovKminMin--\CovKminMax{} of the weight, with trace fitness between \FitOMMin{} and \FitOMMax. On \KminPathN{} of them, where $k_{\min}=|V|-1$, it is a single sequence through all activities (Proposition~\ref{prop:frontier}(c)), which allows only one trace. On \PrecOMEmptyN{} of the 7 logs with $P_{\text{ent}}$, no trace fits it within three skipped events, so its $P_{\text{ent}}$ is 0, and this measure says little about very sparse DFGs. This DFG serves here as a structural baseline rather than a process model. On BPIC 2020, for example, the minimum sound DFG has 55 edges and retains 19\% of the weight, whereas the optimal DFG at the sparse knee, with 7 more edges, retains 66\%. Over all logs, the sparse knee lies a median of \FrontMedianDk{} edges above $k_{\min}$ and retains \CovGainMedian\,pp more weight. From $\OPT(k_{\min})$ to the knee DFGs, trace fitness rises on \DecompKminToKneeWins{} of the 13 logs for the sparse knee (median \DecompKminToKneeMedian\,pp; on BPIC 2014 it falls by 0.5\,pp) and on all 13 for the wide knee (median \DecompFourKminToKneeMedian\,pp).
Table~\ref{tab:pareto_summary} summarises the frontiers and their knees in both windows on the \FrontNLogs{} logs, and Fig.~\ref{fig:pareto_grid} shows them with the heuristic DFGs.

Optimal edge sets are often not nested. On the real-life logs, the reported optima of consecutive budgets in the sparse window are not nested in \NestNotNested{} of the \NestPairs{} pairs (\NestShare), and in at least one pair on each of the \NestLogsN{} logs checked (BPIC 2015 is left out, as selecting its canonical optima at \FrontWindowBudgetsBpicFifteen{} budgets is slow, see Section~\ref{sec:threats}). In such a pair, when the budget grows by one, an exact slider that shows these optima removes at least one edge (and adds at least two others).
If both optima of such a pair are unique, no filter that only adds edges as the budget grows is optimal at both budgets. With several optima at a budget, however, another choice among them might be nested.

\subsection{RQ5: Knees as default budgets}
\label{sec:knees}

The knees give default budgets that are cheap to find, and at the wide knee the optimal DFG fits better than the Greedy-pruned DFGs of similar size.
The frontiers of BPIC 2017 and BPIC 2015 are not concave within the windows. Even so, on all 13 logs each knee is the last budget of its window whose gain exceeds the mean gain, which Proposition~\ref{prop:knee} guarantees only for concave frontiers. The bisection finds both knees on every log with at most \BisectSolvesMax{} solves, whereas the windows have up to \FrontWindowBudgetsFourBpicEleven{} budgets (BPIC 2011).

\paragraph{Where the knees lie}
The sparse knee $k^{*}_{3}$, a median of \FrontMedianDk{} edges above $k_{\min}$ (Section~\ref{sec:pareto_tradeoffs}), never lies at the end of its window. The wide knee $k^{*}_{4}$ lies a median of \FrontMedianDkFour{} edges above $k_{\min}$ and retains a median of \CovKneeFourMedian{} of the weight. It equals the sparse knee only on UTI Cases. The frontier bends least on BPIC 2012, CCC 2019 and BPIC 2017, so there the knee serves as a default budget rather than marking a visible bend.

\begin{table}[htbp]
\centering
\caption{Knee DFGs $\mathrm{OPT}(k^*_3)$ and $\mathrm{OPT}(k^*_4)$ against the heuristics of~\cite{chapelacampa2022efficient}. $\tilde\Delta k$: median of $(k^* - k_H)/k_H$; $+/=/-$: numbers of logs on which the knee DFG is better ($+$), tied ($=$) or worse ($-$); $\tilde\Delta F$: median of the knee DFG minus $H$, in percentage points; $r_{\text{rb}}$: matched-pairs rank-biserial correlation; $p_{\text{Holm}}$: Holm-corrected $p$-value of the exact two-sided Wilcoxon signed-rank test (Section~\ref{sec:setup_stats}).}
\label{tab:knee_comparison}
\footnotesize %
\resizebox{\ifdim\width>\textwidth\textwidth\else\width\fi}{!}{%
\begin{tabular}{lrrrrrr}
\toprule
& & \multicolumn{4}{c}{Trace fitness, 13 logs} & $P_{\text{ent}}$, 7 logs \\
\cmidrule(lr){3-6} \cmidrule(lr){7-7}
Heuristic $H$ & $\tilde\Delta k$ & $+/=/-$ & $\tilde\Delta F$ & $r_{\text{rb}}$ & $p_{\text{Holm}}$ & $+/=/-$ \\
\midrule
\multicolumn{7}{l}{\textit{$\mathrm{OPT}(k^*_3)$, sparse knee}} \\
G & $-7$\% & 9/1/3 & $+8$ & $+0.64$ & 0.21 & 3/1/3 \\
TWE & $-24$\% & 2/1/10 & $-6$ & $-0.74$ & 0.13 & 4/1/2 \\
TWE+G & $-6$\% & 9/1/3 & $+8$ & $+0.59$ & 0.21 & 4/1/2 \\
SMf & $-26$\% & 2/1/10 & $-8$ & $-0.85$ & 0.048 & 5/1/1 \\
SMf+G & $-7$\% & 9/1/3 & $+8$ & $+0.64$ & 0.21 & 5/1/1 \\
\midrule
\multicolumn{7}{l}{\textit{$\mathrm{OPT}(k^*_4)$, wide knee}} \\
G & 0\% & 11/1/1 & $+26$ & $+0.95$ & 0.013 & 4/1/2 \\
TWE & $-18$\% & 9/1/3 & $+3$ & $+0.69$ & 0.17 & 4/1/2 \\
TWE+G & 0\% & 11/1/1 & $+25$ & $+0.95$ & 0.013 & 4/1/2 \\
SMf & $-20$\% & 7/1/5 & $+1$ & $+0.46$ & 0.21 & 5/1/1 \\
SMf+G & 0\% & 11/1/1 & $+25$ & $+0.97$ & 0.0098 & 4/1/2 \\
\bottomrule
\end{tabular}%
}
\end{table}

\begin{figure*}[tbp]
\centering
\includegraphics[width=\textwidth]{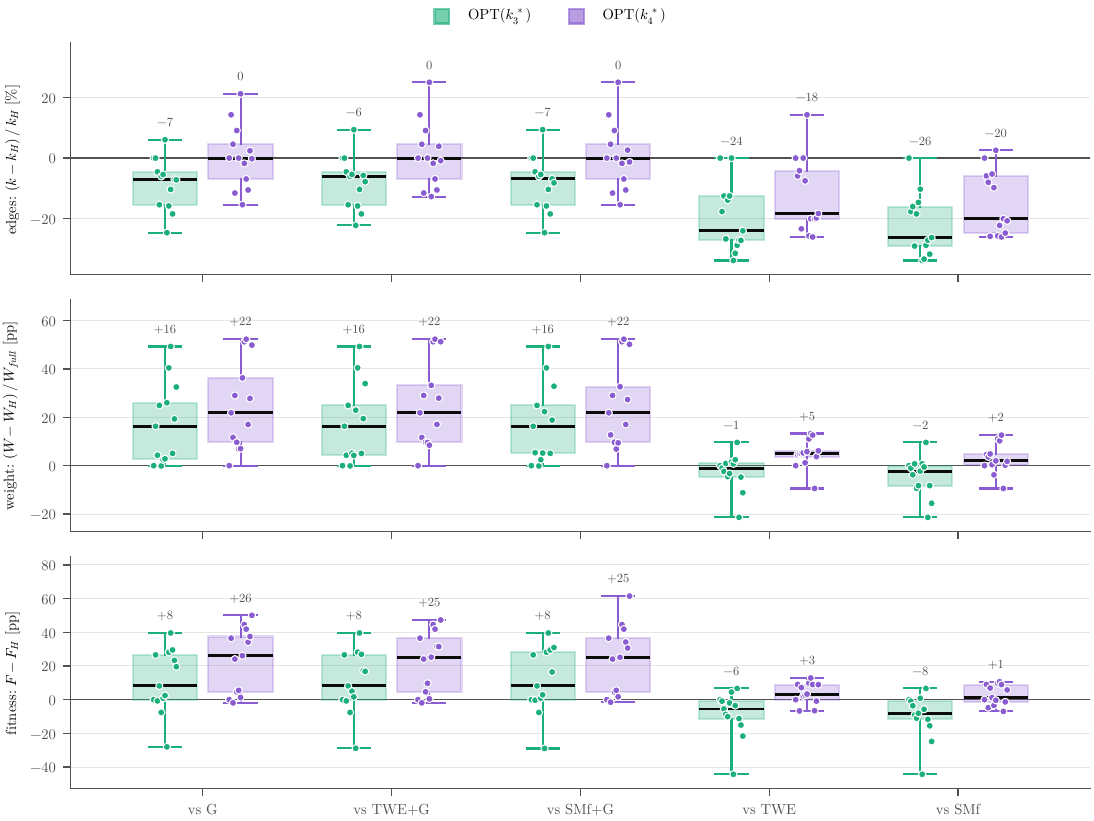}
\caption{Knee DFGs $\OPT(k^{*}_{3})$ and $\OPT(k^{*}_{4})$ against the heuristics of~\cite{chapelacampa2022efficient} on the 13 logs: differences in size, retained weight and trace fitness. Boxes: quartiles; whiskers: minimum to maximum; numbers: medians; points: logs.}
\label{fig:knee_box}
\end{figure*}

\paragraph{Knee DFGs against the heuristics}
Table~\ref{tab:knee_comparison} and Fig.~\ref{fig:knee_box} compare both knee DFGs of each log with the five heuristic DFGs.
The wide knee DFG is about as large as the Greedy-pruned DFGs and fits significantly better (on \FitOKneeFourvsGWins{} of the 13 logs, by a median of \FitOKneeFourvsGMedianDiff\,pp against G). It fits worse only on Sepsis Cases, and on UTI Cases it equals them. Against TWE and SMf, it has about a fifth fewer edges, with no significant fitness difference (medians of \FitOKneeFourvsTWEMedianDiff{} and \FitOKneeFourvsSMfMedianDiff\,pp). The sparse knee DFG is slightly smaller than the Greedy-pruned DFGs and fits better on \FitOKneeThreevsGWins{} of the 13 logs (a median of \FitOKneeThreevsGMedianDiff\,pp against G), but not significantly. Against TWE and SMf, it has about a quarter fewer edges and fits worse on most logs (medians of \FitOKneeThreevsTWEMedianDiff{} and $-8$\,pp). The difference is significant only against SMf, and in only one of three robustness checks (Section~\ref{sec:threats}). Precision, reported without tests, shows no clear difference (Table~\ref{tab:knee_comparison}).

\paragraph{Budget shift}
Splitting the fitness difference into selection and budget shift (Section~\ref{sec:benchmarks}) shows where these differences come from. Against the Greedy-pruned DFGs, the gain comes from selecting better edges. At the wide knee $k^{*}_{4}$, which has about their size, the budget shift is close to zero (mean \DecompFourGreedyBudgetShiftMean\,pp). At the sparse knee $k^{*}_{3}$, the gain from selection outweighs the budget shift in \DecompGreedyTotalPositive{} of the \DecompGreedyN{} pairs.
Against TWE and SMf, the sparse knee DFG fits worse because it is smaller, not because it selects worse edges: the gain from selection outweighs the budget shift in only \DecompPlainTotalPositive{} of the \DecompPlainN{} pairs (Fig.~\ref{fig:decomposition}).
\section{Discussion}
\label{sec:limitations}

This section discusses the implications of the results and the threats to their validity.

\subsection{Implications}
\label{sec:implications}

\paragraph{For researchers}
Because sound edge filtering is NP-hard, it has so far been approached with heuristics~\cite{chapelacampa2022efficient}. NP-hardness, however, does not mean that every instance is hard to solve. On the benchmark of~\cite{chapelacampa2022efficient}, the two-flow MILP with degree cuts solves every instance to proven optimality, mostly in under a second. On such logs, exact optima can serve as a reference for any new heuristic, and its two gaps, excess size and selection loss, can be reported separately. The fewest-edges objective keeps too little behaviour, so a more useful formulation is the fixed-budget variant, whose optima cannot in general be obtained by adding edges as the budget grows (Proposition~\ref{prop:nested}).

\paragraph{For tool developers}
Process-mining tools commonly filter a DFG with a frequency threshold slider~\cite{vanderaalst2019practitioner}. Such a slider produces nested graphs, so where the optima of two budgets are not nested, the DFGs it displays cannot be optimal at both. Analysts set such thresholds largely by trial and error, and previews of their effect, such as DFGs at several thresholds, as well as sliders annotated with the data distribution, have been proposed to help them~\cite{tominski2026towards}.
The exact frontier could serve as such an annotation, showing the largest frequency that a sound DFG can retain at each budget, with the knees as default positions of the slider.
On 7 of the 13 logs, an optimum for every budget of a knee window is computed in under a second, and on 4 more in under a minute (Table~\ref{tab:pareto_summary}), so these optima could be prepared when the log is loaded.
On the two largest logs, a window takes from \FrontWindowTotalBpicEleven\,s to over 2\,h, but bisection finds each knee within 7\,min (Table~\ref{tab:pareto_summary}).
Because the optima are often not nested, an exact slider could make an edge disappear when the budget grows, but the exact optima can serve as the reference for nested filters.

\paragraph{For analysts}
The minimum sound DFG is a lower reference, not a model to read.
The two knees are reproducible defaults: the sparse knee gives a compact DFG, and the wide knee a DFG that is similar in size to the Greedy-pruned DFGs but fits the log better. Maximum frequency, however, does not mean maximum behavioural quality.
As the budget grows, precision can rise or fall, and even fitness can fall, so the filtered DFG should be checked against the log.

\subsection{Threats to validity}
\label{sec:threats}

\paragraph{Construct validity}
The weight counts directly-follows occurrences, not traces, so objectives that reward trace-level behaviour may select different edges.
Weight and fitness are related by construction, so part of the fitness advantage at equal size follows from the higher weight. The pairs in which the optimal DFG fits worse show that the two are not the same. Precision is the more independent check, but it is available only for 7 logs, on which the fitness gains are small (Section~\ref{sec:conformance_results}). Other measures, such as generalisation or user understanding, may rank the DFGs differently, and a smaller DFG is not necessarily easier to understand.

Three robustness checks use the log-level fitness, restore the self-loops observed in the log, and apply the lifecycle classifier on BPIC 2012 and BPIC 2017. All five equal-size comparisons stay significant in every check, and so does the advantage of the wide knee DFG over the Greedy-pruned DFGs, except against TWE+G under the lifecycle classifier ($p_{\text{Holm}}={}$\SubOKneeFourvsTWEGPHolmAll).
The disadvantage of the sparse knee DFG against SMf is less robust, as it is not significant in two of the three checks.

\paragraph{Internal validity}
The heuristic DFGs reproduce those published with~\cite{chapelacampa2022efficient} (Section~\ref{sec:setup_heuristics}).
In~\cite[Table~5]{chapelacampa2022efficient}, edges are added to the heuristic DFGs up to a common number, so values are comparable only where a heuristic DFG already has this number. To two decimals, the retained weights agree in all 32 such cases, $P_{\text{ent}}$ in 18 of 19 and fitness in 24 of 32 (26 within 0.01).
The one differing $P_{\text{ent}}$ value of~\cite{chapelacampa2022efficient} (G on CCC 2019) lies within the range of ten runs of the original Entropia. The fitness on BPIC 2012 and BPIC 2017 is higher here because of the event classifier (Section~\ref{sec:quality}). With the lifecycle classifier, the values of~\cite{chapelacampa2022efficient} are reproduced exactly on BPIC 2012 and closely on BPIC 2017. Solve times are reported for one solver, HiGHS, on one machine.

\paragraph{Statistical and external validity}
With 13 logs, the tests have limited power, and even a clear advantage may not reach significance after Holm's correction (Section~\ref{sec:setup_stats}).
The 13 logs are the benchmark of~\cite{chapelacampa2022efficient}, so they were not selected to favour the exact method. %
The knees depend on the detector and on the window (medians of \FrontMedianDk{} and \FrontMedianDkFour{} edges above the minimum in the two windows used here). Logs from other domains may give different results.

\paragraph{Scope}
The experiments include no threshold filter. The statements about threshold sliders rest on Proposition~\ref{prop:nested} and on the non-nested optima of the real-life logs, and they show that a nested filter can lose weight, not how much.
Solve times are known only up to the size of these logs. On BPIC 2015, one solve can take minutes, and the choice among alternative optima, which a deterministic tool needs, is costly. Much larger graphs may therefore need a time limit with a reported gap, or a decomposition.
Since all activities are kept, as in~\cite{chapelacampa2022efficient}, even the minimum sound DFG is too large to read on logs with hundreds of activities.
\section{Conclusion}
\label{sec:conclusion}

Sound edge filtering in the fewest-edges variant of Chapela-Campa et al.~\cite{chapelacampa2022efficient} is NP-hard, but on all 13 real-life logs of their benchmark a compact two-flow MILP solves it to proven optimality, on \TimeLexUnderOne{} of them in under a second and on all within \TimeLexMax\,s.
Measured against these optima, no heuristic reaches the minimum size on any of the 13 logs, and on 12 of them every heuristic retains less frequency than the optimum of its own size (a median loss of \EqbWGapTWEMedian{} or \EqbWGapGMedian, depending on the heuristic).
On 3 logs, the Greedy-pruned DFGs even retain less frequency than the minimum sound DFG, despite having more edges. Optimal DFGs of the same size fit the log significantly better, but their precision shows no systematic difference on the 7 logs on which it can be computed.

The exact frontier, obtained from a new fixed-budget variant of the problem, shows that the fewest-edges objective is too strict. The minimum sound DFG is a single sequence of activities on \KminPathN{} logs, and a median of \FrontMedianDk{} further edges reaches the sparse knee and raises the retained frequency by a median of \CovGainMedian\,pp. Optimal edge sets of consecutive budgets are often not nested (\NestShare{} of the pairs checked in the sparse windows), so threshold-based filtering, whose edge sets are nested, is not optimal at every budget.
The knees give two default budgets, each found by bisection with at most \BisectSolvesMax{} solves. The sparse knee DFG has about a quarter fewer edges than the TWE and SMf DFGs, at a median cost of 6 to 8\,pp of fitness, a cost that is significant only against SMf, and not robustly. The wide knee DFG, a median of \FrontMedianDkFour{} edges above the minimum, is similar in size to the Greedy-pruned DFGs and fits significantly better than they do. Against TWE and SMf, it keeps about a fifth fewer edges, with no significant difference in fitness.

Exact filtering at a chosen budget is therefore practical on logs of this size, and the method applies to any directed graph with positive edge weights in which every vertex lies on a path from an entry to an exit vertex. Future work includes filters that trade the number of edges against fitness, precision, structural complexity or trace-level behaviour, joint filtering of activities and edges, exact filtered DFGs as input to discovery algorithms, and user studies of how filtering affects understandability.

\section*{Funding and declaration of competing interest}
This research was supported by the research subsidy of AGH University of Krakow. The~author declares that he has no known competing financial interests or personal relationships that could have appeared to influence the work reported in this paper.

\section*{Declaration of generative AI and AI-assisted technologies in the manuscript preparation process}
During the preparation of this work, the author used the Antigravity IDE (Google), with the Gemini (Google) and Claude (Anthropic) models, to implement and test the computation pipeline and to format figures and tables, and Claude (Anthropic) to revise, reword and proofread the text. The method design and the interpretation of the results are the author's own. The author reviewed and validated all code and text and takes full responsibility for the content of the published article.

\section*{Data availability}
The event logs are publicly available (4TU.ResearchData and the BPI Challenges), and the full and heuristic DFGs are those released by Chapela-Campa et al.~\cite{chapelacampa2022efficient}.
The code and configuration of the pipeline, the patch to Entropia with its build scripts, and all results, including the optimal DFGs with their certificates and the $p$-values of all tests, are available under the AGPL-3.0 licence at \url{https://github.com/kluza/exact-dfg-filtering}, release v1.0.0. All models are solved with the open-source solver HiGHS~\cite{huangfu2018highs}.

\bibliographystyle{elsarticle-num}
\bibliography{references}

\end{document}